\documentclass[aps,physrev,reprint,superscriptaddress,nofootinbib,floatfix]{revtex4-2}

\usepackage{amsmath,amssymb,amsfonts,bm}
\usepackage{graphicx}
\graphicspath{{./}}
\usepackage{mathtools}
\usepackage[hidelinks]{hyperref}

\begin{document}
	
	\title{Berry-Phase Control and Quantum Metrology of Synthetic Weyl Geometry in Acoustically Driven Confined Systems
	}
	
	\author{Reza Moazzemi}
	\email{r.moazzemi@qom.ac.ir}
	\affiliation{Department of Physics, Faculty of Science, University of Qom, Ghadir Blvd., Qom 371614-6611, I.R. Iran}
	
	\date{\today}
	
	\begin{abstract}
		We develop a framework for controlling the quantum geometry of a particle confined by a deformable spherical boundary. Two independent quadrupolar deformations couple the $m=\pm1$ states of an $l=1$ manifold and generate a conical degeneracy. A static axial quadrupole isolates this doublet from the $m=0$ level, while an orbital Zeeman control supplies a third Pauli component and creates a Weyl point in a synthetic three-dimensional control space. We derive the quantum metric, Berry-curvature monopole, Chern numbers, and field-tunable geometric phase. Two phase-controlled acoustic modes generate circular trajectories in the quadrupolar plane, for which the driven doublet has an exact rotating-frame Floquet solution. The resulting quasienergies and intraband optical sidebands are obtained within a single-conduction-electron model. We further derive quantum-Fisher-information bounds and formulate phase-sensitive readout of the geometric phase. A material mapping connects the boundary coordinates to interface displacement, strain, and piezoelectric potentials, while a Floquet-Markov treatment expresses relaxation and dephasing through bath spectra and Floquet matrix elements. Finally, a device-scale screening based on reported InAs/GaAs surface-acoustic-wave amplitudes quantifies the acoustic enhancement and static-anisotropy compensation required for adiabatic control. The predicted intraband transitions are distinguished from the interband excitonic photoluminescence measured in existing SAW experiments. These results establish a testable route from boundary-controlled quantum geometry to spectroscopic and metrological observables.
	\end{abstract}
	
	\maketitle
	
	\section{Introduction}
	\label{sec:introduction}
	
	The geometry of quantum states provides a useful language for describing how eigenstates respond to changes in externally controlled parameters. For an adiabatically transported state, the Berry phase records the geometric contribution to its accumulated phase, while the quantum geometric tensor (QGT) combines this phase information with a metric that measures the distinguishability of neighboring states \cite{Berry1984,Simon1983,ProvostVallee1980}. The real part of the QGT is the quantum metric and its imaginary part is related to the Berry curvature. These quantities provide operational descriptors across condensed-matter physics and quantum optics; recent reviews discuss their roles in optical response, transport, and interacting quantum systems \cite{Torma2023,Yu2025}. The experimental reconstruction of the QGT in a crystalline solid using polarization-, spin-, and angle-resolved photoemission further illustrates the growing effort to access quantum geometry spectroscopically \cite{Kang2025}.
	
	A particularly transparent setting for quantum geometry is a finite-dimensional subspace whose effective Hamiltonian depends on a small number of control parameters. An isolated conical degeneracy produces a geometric phase around closed loops and a quantum metric that quantifies local state sensitivity. In the confined $l=1$ manifold studied here, two independent quadrupolar boundary coordinates couple the $m=\pm1$ states and generate such a degeneracy. A static axial quadrupole separates this doublet from the $m=0$ level, while an orbital magnetic field supplies a third independent Pauli component. The resulting three-parameter Hamiltonian realizes a Weyl point in synthetic control space: the planar Berry-phase singularity becomes a Berry-curvature monopole with quantized flux through a closed control surface.
	
	Confined quantum systems offer a natural route to engineering such parameter-dependent Hamiltonians. Their discrete spectra depend on the shape and boundary conditions of the confining region, and a small boundary displacement can couple states that are degenerate in a symmetric reference geometry. The first variation of Dirichlet Laplacian eigenvalues under boundary motion is described by Hadamard-type shape-derivative formulae \cite{SuzukiTsuchiya2024}. For a degenerate eigenspace, the corresponding boundary bilinear form is projected onto that eigenspace and diagonalized using degenerate perturbation theory \cite{Kato1995}. This provides a direct connection between mechanical deformation and the effective Hamiltonian of a confined particle. In a spherical geometry, quadrupolar deformations are especially useful because their angular structure couples selected magnetic sublevels while preserving a compact analytic description.
	
	The present study is also connected to earlier analyses of geometric phases in spherical hard-wall traps with moving boundaries. The Berry phase for an adiabatically varying spherical well, together with the corresponding one-dimensional problem, was considered in Ref.~\cite{Moazzemi2019}. The subsequent study of an oscillating spherical trap addressed approximate solutions of the time-dependent Schr\"odinger equation and transition-rate signatures in an acousto-optic setting \cite{MoazzemiFazeli2023}. Building on these studies, we introduce two independent quadrupolar deformation coordinates that extend the control beyond isotropic changes of the spherical radius. Their action within a degenerate $l=1$ manifold generates a conical degeneracy in a two-dimensional parameter space. A fixed axial quadrupole and an orbital Zeeman control then embed this degeneracy as a Weyl point in a three-dimensional synthetic parameter space, allowing the Berry curvature and Chern number to be studied together with Floquet-resolved optical response.
	
	Acoustic control of semiconductor quantum dots is experimentally motivated by established work on strain-driven modulation of optical transitions. Surface acoustic waves have been used to couple to optically addressable quantum dots, with time-domain and spectroscopic methods reviewed by Weiß and Krenner \cite{WeissKrenner2018}; resolved acoustic sidebands in photoluminescence and resonant spectroscopy were demonstrated by Metcalfe et al. \cite{Metcalfe2010}. More recently, acousto-optical Floquet engineering of single-photon emitters, including the interplay of periodic acoustic modulation and optical driving, has been reviewed in detail by Groll et al. \cite{Groll2026}. These works establish that acoustic modulation and Floquet optical spectra are active and experimentally grounded areas. The SAW photoluminescence experiments cited here probe interband excitonic emission. By contrast, the optical response derived in this work is the intraband dipole response of a single conduction electron between confined $s$- and $p$-like orbitals. The cited experiments provide an experimental benchmark for acoustic actuation, while the present calculation predicts a distinct intraband transition of the confined conduction electron. Here we use two controlled quadrupolar boundary coordinates to steer a confined-state manifold around a conical degeneracy and derive its intraband optical signatures. The same quantum metric fixes the quantum Fisher information of the projected eigenstates, connecting the geometric response to precision bounds for estimating the acoustic and magnetic controls. The phase-sensitive protocol further permits a direct comparison between the pointwise information carried by an instantaneous eigenstate and the information accumulated along a complete geometric cycle \cite{Liu2020QFIM,Guo2016BerryCurvature}.
	
	Time-periodic control naturally leads to Floquet theory. The standard formulation replaces a periodically driven Schr\"odinger equation by a stationary eigenvalue problem in an extended Hilbert space, with quasienergies defined modulo the drive quantum \cite{Shirley1965,Sambe1973}. In optical spectroscopy, periodic modulation can redistribute transition strength among frequency components separated by integer multiples of the modulation frequency. Acoustically generated sidebands have already been observed in quantum-dot emission \cite{Metcalfe2010}; here we derive the corresponding sideband frequencies and weights for a driven, coherently coupled $p$-like doublet. We extract the geometric phase through a phase-sensitive comparison with a coherent reference, while the spectral intensities provide complementary information about the driven-state composition.
	
	In this paper, we construct an analytically controlled reference model that connects boundary-shape control, quantum geometry, Floquet dynamics, and optical readout. We first derive the two-parameter $m=\pm1$ Hamiltonian from the Hadamard shape derivative and recover its quantum metric and Berry phase. We then add a small static axial quadrupole and an orbital Zeeman term. This extension isolates the doublet from the $m=0$ state and produces a Weyl point in the three-dimensional control space $(\lambda_1,\lambda_2,\Delta_B)$. We calculate the full two-level QGT, its Berry-curvature monopole, the associated Chern numbers, and the Berry phase for loops at finite magnetic bias. An effective pair of independently driven acoustic modes supplies the two time-dependent quadrupolar coordinates. The magnetically biased driven problem is solved exactly in a rotating frame, yielding field-dependent Floquet quasienergies, optical sideband weights, and a phase-sensitive readout proposal. We also evaluate the leading admixture of states outside the selected manifold for one illustrative parameter set.
	
	The theory separates the quantum-geometric structure from the material inputs that set its implementation. Elastic eigenmodes determine the normal interface displacement and hence the effective boundary coordinates. In a semiconductor dot, the conduction-band effective mass, deformation-potential shift, piezoelectric potential, and electron--phonon spectra determine the projected electronic corrections and open-system rates. We derive the corresponding projection formulas and Floquet-Markov rate expressions, and quantify how quasistatic magnetic and acoustic-control noise modifies interferometric coherence. These results define a direct route to device-specific predictions once the heterostructure geometry, elastic eigenmodes, and material constants are supplied. The orbital response is retained to leading Zeeman order in a fixed spin sector; diamagnetic and spin--orbit terms enter as higher-order corrections. The doublet-isolation and external-state-admixture criteria specify the regime in which the synthetic Weyl description applies.
	
	The paper is organized as follows. Sections~\ref{sec:model}--\ref{sec:quantum_geometry} develop the spherical-well model, boundary perturbation, effective doublet, external-state coupling, and zero-field QGT. Section~\ref{sec:weyl} introduces the axial bias and orbital Zeeman control and derives the Weyl-point geometry and Chern numbers. Sections~\ref{sec:acoustic_drive}--\ref{sec:optical_response} present the two-mode acoustic forcing, the zero-field Floquet solution, and its optical response, while Sec.~\ref{sec:magnetofloquet} derives the finite-field Floquet spectrum. Section~\ref{sec:material_open_system} maps the effective controls onto semiconductor-dot parameters and develops the Floquet-Markov and quasistatic-noise descriptions. The phase-sensitive protocol and the quantum-metrology analysis are presented in Secs.~\ref{sec:interferometry} and~\ref{sec:quantum_metrology}, respectively. Section~\ref{sec:discussion} summarizes the unified results and identifies the inputs needed for device-specific predictions.
	
	\section{Spherical confinement and unperturbed states}
	\label{sec:model}
	
	We consider a particle of mass $m$ confined inside a
	three-dimensional spherical region of radius $R_0$
	by an infinite hard-wall potential. The unperturbed
	Hamiltonian is
	
	\begin{equation}
		H_0 =
		-\frac{\hbar^2}{2m}\nabla^2+V_0(r),
		\label{eq:H0}
	\end{equation}
	
	where
	
	\begin{equation}
		V_0(r)=
		\begin{cases}
			0, & r<R_0,\\
			\infty, & r\geq R_0.
		\end{cases}
		\label{eq:V0}
	\end{equation}
	
	The wave functions satisfy the boundary condition
	
	\begin{equation}
		\psi(r=R_0,\theta,\phi)=0.
		\label{eq:hardwall_bc}
	\end{equation}
	
	The normalized eigenfunctions are
	
	\begin{equation}
		\psi_{nlm}(r,\theta,\phi)
		=
		N_{nl}\,
		j_l\left(\beta_{nl}\frac{r}{R_0}\right)
		Y_{lm}(\theta,\phi),
		\label{eq:eigenfunctions}
	\end{equation}
	
	where $j_l(x)$ is a spherical Bessel function,
	$Y_{lm}(\theta,\phi)$ is a spherical harmonic, and
	$\beta_{nl}$ is the $n$th positive zero of $j_l$:
	
	\begin{equation}
		j_l(\beta_{nl})=0.
		\label{eq:bessel_zeros}
	\end{equation}
	
	The corresponding energy eigenvalues are
	
	\begin{equation}
		E_{nl}
		=
		\frac{\hbar^2\beta_{nl}^2}{2mR_0^2}.
		\label{eq:unperturbed_energies}
	\end{equation}
	
	Using the radial normalization condition, we obtain
	
	\begin{equation}
		N_{nl}
		=
		\frac{\sqrt{2}}
		{R_0^{3/2}j_{l+1}(\beta_{nl})}.
		\label{eq:normalization}
	\end{equation}
	
	The sign of this normalization constant is retained
	according to the sign of the spherical Bessel function
	at the relevant zero.
	
	Differentiating Eq.~\eqref{eq:eigenfunctions} with
	respect to the radial coordinate and using
	
	\begin{equation}
		j_l'(\beta_{nl})=-j_{l+1}(\beta_{nl}),
	\end{equation}
	
	we find
	
	\begin{equation}
		\left.
		\frac{\partial\psi_{nlm}}{\partial r}
		\right|_{r=R_0}
		=
		-\frac{\sqrt{2}\beta_{nl}}{R_0^{5/2}}
		Y_{lm}(\theta,\phi).
		\label{eq:boundary_derivative}
	\end{equation}
	
	The $l=1$ manifold is threefold degenerate, with basis
	states $m=-1,0,+1$. We focus on this manifold in the
	following analysis.
	
	\section{Quadrupolar boundary deformations}
	\label{sec:boundary_perturbation}
	
	We introduce a time-dependent deformation of the
	spherical boundary:
	
	\begin{equation}
		R(\theta,\phi,t)
		=
		R_0\left[
		1+\lambda_1(t)f_1(\theta,\phi)
		+\lambda_2(t)f_2(\theta,\phi)
		\right],
		\label{eq:deformed_boundary}
	\end{equation}
	
	where $\lambda_1(t)$ and $\lambda_2(t)$ are
	dimensionless deformation parameters and
	
	\begin{align}
		f_1(\theta,\phi)
		&=
		\sin^2\theta\cos(2\phi),
		\label{eq:f1}
		\\
		f_2(\theta,\phi)
		&=
		\sin^2\theta\sin(2\phi).
		\label{eq:f2}
	\end{align}
	
	Both deformation profiles have zero angular average:
	
	\begin{equation}
		\int d\Omega\,f_i(\theta,\phi)=0,
		\qquad i=1,2.
	\end{equation}
	
\begin{figure*}[!t]
		\centering
		\includegraphics[width=0.88\textwidth]{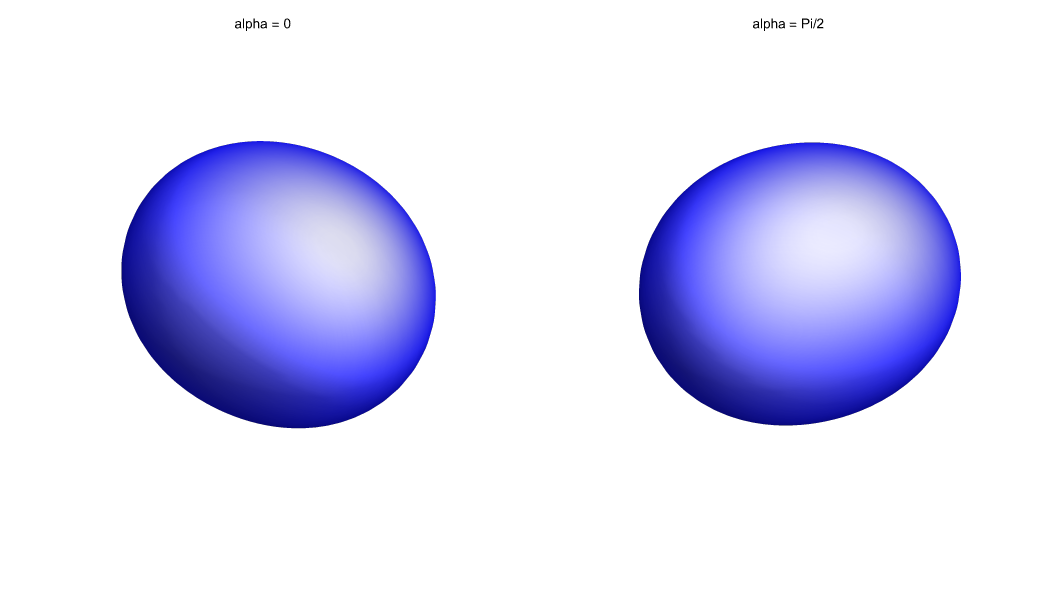}
		\caption{Two orientations of the quadrupolarly deformed spherical boundary. The surfaces correspond to $\alpha=0$ and $\alpha=\pi/2$ in $R(\theta,\phi)=R_0[1+\rho\sin^2\theta\cos(2\phi-\alpha)]$, with the illustrative deformation amplitude $\rho=0.12$. These surfaces visualize the two quadrupolar orientations used in the effective Hamiltonian.}
		\label{fig:quadrupolar_boundary}
	\end{figure*}

	Consequently, the volume enclosed by the deformed
	boundary is unchanged to first order in the deformation
	parameters. The two boundary orientations are illustrated in Fig.~\ref{fig:quadrupolar_boundary}.

	For a small normal displacement $u_n$ of a Dirichlet
	boundary, the Hadamard shape-derivative relation \cite{SuzukiTsuchiya2024} gives the first-order matrix element of the
	Hamiltonian perturbation is
	
	\begin{equation}
		(\delta H)_{ab}
		=
		-\frac{\hbar^2}{2m}
		\int_{\partial\Omega_0}
		u_n(\partial_n\psi_a^*)
		(\partial_n\psi_b)\,dS.
		\label{eq:shape_derivative}
	\end{equation}
	
	For the deformation in Eq.~\eqref{eq:deformed_boundary},
	the normal displacement evaluated on the original
	spherical boundary is
	
	\begin{equation}
		u_n(\theta,\phi,t)
		=
		R_0\left[
		\lambda_1(t)f_1(\theta,\phi)
		+\lambda_2(t)f_2(\theta,\phi)
		\right].
		\label{eq:normal_displacement}
	\end{equation}
	
	Substituting Eq.~\eqref{eq:boundary_derivative} into
	Eq.~\eqref{eq:shape_derivative}, and restricting the
	calculation to a fixed $n$ and $l=1$, gives
	
	\begin{equation}
		(\delta H)_{m'm}
		=
		-2E_{n1}
		\int d\Omega\,
		\left[
		\lambda_1 f_1+\lambda_2 f_2
		\right]
		Y_{1m'}^*Y_{1m}.
		\label{eq:angular_perturbation}
	\end{equation}
	
	We define the angular matrices
	
	\begin{equation}
		A^{(i)}_{m'm}
		=
		\int d\Omega\,
		Y_{1m'}^*(\theta,\phi)
		f_i(\theta,\phi)
		Y_{1m}(\theta,\phi),
		\qquad i=1,2.
		\label{eq:angular_matrices}
	\end{equation}
	
	Using the ordered basis
	$\{|1,-1\rangle,|1,0\rangle,|1,+1\rangle\}$,
	the angular integrations yield
	
	\begin{equation}
		A^{(1)}
		=
		\begin{pmatrix}
			0 & 0 & -\dfrac{2}{5}\\
			0 & 0 & 0\\
			-\dfrac{2}{5} & 0 & 0
		\end{pmatrix},
		\label{eq:A1}
	\end{equation}
	
	and
	
	\begin{equation}
		A^{(2)}
		=
		\begin{pmatrix}
			0 & 0 & -\dfrac{2i}{5}\\
			0 & 0 & 0\\
			\dfrac{2i}{5} & 0 & 0
		\end{pmatrix}.
		\label{eq:A2}
	\end{equation}
	
	The corresponding perturbation matrices are
	
	\begin{equation}
		V_1=-2E_{n1}A^{(1)}
		=
		\frac{4E_{n1}}{5}
		\begin{pmatrix}
			0&0&1\\
			0&0&0\\
			1&0&0
		\end{pmatrix},
		\label{eq:V1}
	\end{equation}
	
	and
	
	\begin{equation}
		V_2=-2E_{n1}A^{(2)}
		=
		\frac{4E_{n1}}{5}
		\begin{pmatrix}
			0&0&i\\
			0&0&0\\
			-i&0&0
		\end{pmatrix}.
		\label{eq:V2}
	\end{equation}
	
	Both matrices are Hermitian.
	
	\section{Effective Hamiltonian in the \texorpdfstring{$l=1$}{l=1} manifold}
	\label{sec:effective_model}
	
	To first order in the deformation parameters, the
	effective Hamiltonian in the three-dimensional $l=1$
	subspace is
	
	\begin{equation}
		H_{\mathrm{eff}}
		=
		E_{n1}I_3+\lambda_1V_1+\lambda_2V_2.
		\label{eq:Heff3}
	\end{equation}
	
	Explicitly,
	
	\begin{equation}
		H_{\mathrm{eff}}
		=
		E_{n1}I_3+
		\frac{4E_{n1}}{5}
		\begin{pmatrix}
			0&0&\lambda_1+i\lambda_2\\
			0&0&0\\
			\lambda_1-i\lambda_2&0&0
		\end{pmatrix}.
		\label{eq:Heff3_explicit}
	\end{equation}
	
	At this order, the state with $m=0$ is decoupled from
	the states with $m=\pm1$. The nontrivial dynamics
	therefore takes place in the two-dimensional subspace
	spanned by $\{|1,-1\rangle,|1,+1\rangle\}$.
	
	In this basis, the reduced Hamiltonian becomes
	
	\begin{equation}
		H_2
		=
		E_{n1}I_2+
		g\left(\lambda_1\sigma_x-\lambda_2\sigma_y\right),
		\label{eq:H2}
	\end{equation}
	
	where
	
	\begin{equation}
		g=\frac{4E_{n1}}{5}
		=\frac{2\hbar^2\beta_{n1}^2}{5mR_0^2}.
		\label{eq:g}
	\end{equation}
	
	The three first-order energy eigenvalues are
	
	\begin{align}
		E_0&=E_{n1},
		\\
		E_\pm&=
		E_{n1}\pm
		g\sqrt{\lambda_1^2+\lambda_2^2}.
		\label{eq:energies_deformed}
	\end{align}
	
	It is useful to introduce polar coordinates in the
	deformation-parameter space:
	
	\begin{equation}
		\lambda_1=\rho\cos\alpha,
		\qquad
		\lambda_2=\rho\sin\alpha.
		\label{eq:parameter_polar}
	\end{equation}
	
	The reduced Hamiltonian can then be written as
	
	\begin{equation}
		H_2-E_{n1}I_2
		=
		g\rho
		\begin{pmatrix}
			0&e^{i\alpha}\\
			e^{-i\alpha}&0
		\end{pmatrix}.
		\label{eq:H2_polar}
	\end{equation}
	
	The degeneracy of the two eigenvalues occurs at
	
	\begin{equation}
		\lambda_1=\lambda_2=0.
		\label{eq:degeneracy}
	\end{equation}
	
\begin{figure}[!htbp]
		\centering
		\includegraphics[width=\columnwidth]{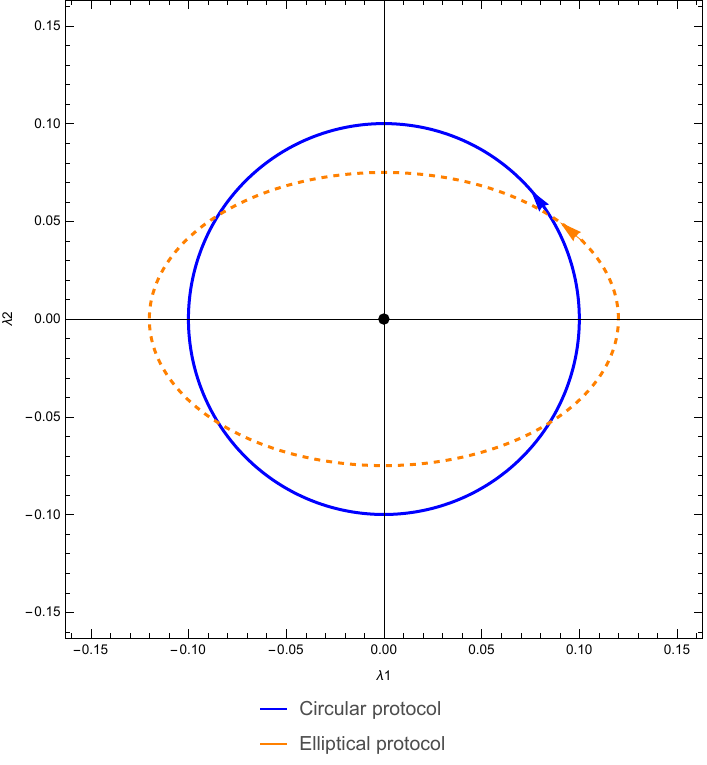}
		\caption{Representative closed trajectories in the deformation-parameter plane $(\lambda_1,\lambda_2)$. The solid curve is a circular path and the dashed curve is an elliptical path; both enclose the conical degeneracy at the origin and have the same winding orientation. Both paths wind once around the degeneracy.}
		\label{fig:parameter_paths}
	\end{figure}

	In the two-dimensional parameter space, this point
	is a conical degeneracy of the reduced Hamiltonian. Representative loops around this point are shown in Fig.~\ref{fig:parameter_paths}.
	
	\section{Coupling to states outside the selected manifold}
	\label{sec:external_coupling}
	
	The effective Hamiltonian derived above describes the dynamics projected onto a fixed $l=1$ multiplet. The selection rules also identify the channels through which this multiplet is dressed by states elsewhere in the Hilbert space; we quantify that dressing below.
	
	For two arbitrary eigenstates of the spherical well,
	the first-order boundary perturbation matrix element is
	
	\begin{align}
		&\langle n'l'm'|\delta H|nlm\rangle
		\nonumber\\
		&=
		-\frac{\hbar^2\beta_{n'l'}\beta_{nl}}{mR_0^2}
		\left[
		\lambda_1 A^{(1)}_{n'l'm';nlm}
		+
		\lambda_2 A^{(2)}_{n'l'm';nlm}
		\right],
		\label{eq:general_boundary_matrix_element}
	\end{align}
	
	where
	
	\begin{equation}
		A^{(i)}_{n'l'm';nlm}
		=
		\int d\Omega\,
		Y_{l'm'}^* f_i Y_{lm}.
		\label{eq:general_angular_integral}
	\end{equation}
	
	The angular profiles $f_1$ and $f_2$ are linear
	combinations of spherical harmonics with angular
	momentum $l=2$ and magnetic quantum numbers $m=\pm2$.
	The angular momentum addition rules and parity
	therefore restrict the allowed final angular momenta
	to
	
	\begin{equation}
		l'=1,\;3
	\end{equation}
	
	for an initial state with $l=1$. The azimuthal
	dependence imposes
	
	\begin{equation}
		m'=m\pm2.
	\end{equation}
	
	The $m=0$ state couples to the $l'=3$, $m'=\pm2$ channels. The $m=\pm1$ states couple to radial excitations in the $l'=1$ sector and to the symmetry-allowed $l'=3$ channels. These selection rules determine the external-state channels included in the admixture estimate.
	
	Let $P$ denote the projector onto the selected
	three-dimensional subspace with fixed $n$ and $l=1$,
	and let $Q=1-P$. The first-order admixture from
	states outside this subspace is
	
	\begin{equation}
		|\chi_s^{(1)}\rangle_{\mathrm{out}}
		=
		\sum_{a\notin P}
		\frac{
			\langle a|\delta H|\chi_s^{(0)}\rangle
		}{
			E_{n1}-E_a
		}|a\rangle.
		\label{eq:external_state_correction}
	\end{equation}
	
	A useful measure of the external-state admixture is
	
	\begin{equation}
		\mathcal{M}_s
		=
		\left\|
		|\chi_s^{(1)}\rangle_{\mathrm{out}}
		\right\|.
		\label{eq:mixing_measure}
	\end{equation}
	
	The norm $\mathcal M_s$ is the perturbative control parameter for the projected description. Values $\mathcal M_s\ll1$ along the control protocol quantify the smallness of external-state dressing and establish the accuracy of the reduced manifold at first order.
	
	The optical ground state is dressed through the symmetry-allowed $l'=2$, $m'=\pm2$ channels. Its first-order diagonal quadrupole shift vanishes by angular-momentum selection rules, while its leading external admixture is defined by
	\begin{equation}
		|\chi_g^{(1)}\rangle_{\rm out}=\sum_{a\notin P_g}
		\frac{\langle a|\delta H|g\rangle}{E_g-E_a}|a\rangle,
		\qquad
		\mathcal M_g=\left\|\,|\chi_g^{(1)}\rangle_{\rm out}\,\right\|,
		\label{eq:ground_mixing_measure}
	\end{equation}
	where $P_g$ projects onto the chosen unperturbed ground state. The accuracy of the leading optical matrix elements is governed jointly by this ground-state admixture and the excited-state admixture in Eq.~\eqref{eq:mixing_measure}; higher-accuracy optical spectra follow by dressing both states consistently. In the Weyl extension of Sec.~\ref{sec:weyl}, the static axial profile $f_0$ is included in the perturbation sum; it adds an $m'=0$ channel for the $s$-wave ground state. The numerical estimates reported there use all three profiles and explicitly retain the corresponding radial and angular channels.
	
	\section{Quantum geometric tensor and Berry phase}
	\label{sec:quantum_geometry}
	
	We now investigate the quantum geometry associated
	with the eigenstates of the reduced Hamiltonian
	in Eq.~\eqref{eq:H2}. Introducing the vector
	
	\begin{equation}
		\mathbf{d}
		=
		g(\lambda_1,-\lambda_2,0),
	\end{equation}
	
	the Hamiltonian can be expressed as
	
	\begin{equation}
		H_2=E_{n1}I_2+\mathbf{d}\cdot\boldsymbol{\sigma}.
		\label{eq:H_d_vector}
	\end{equation}
	
	The corresponding unit vector is
	
	\begin{equation}
		\mathbf{n}
		=
		\frac{\mathbf{d}}{|\mathbf{d}|}
		=
		(\cos\alpha,-\sin\alpha,0).
		\label{eq:n_vector}
	\end{equation}
	
	For $\rho>0$, normalized eigenvectors can be chosen as
	
	\begin{equation}
		|u_+(\alpha)\rangle
		=
		\frac{1}{\sqrt{2}}
		\begin{pmatrix}
			e^{i\alpha}\\
			1
		\end{pmatrix},
		\qquad
		|u_-(\alpha)\rangle
		=
		\frac{1}{\sqrt{2}}
		\begin{pmatrix}
			e^{i\alpha}\\
			-1
		\end{pmatrix}.
		\label{eq:eigenvectors}
	\end{equation}
	
	The quantum geometric tensor for either branch is
	defined by
	
	\begin{equation}
		Q_{ij}^{(\pm)}
		=
		\langle\partial_i u_\pm|
		\left(1-|u_\pm\rangle\langle u_\pm|\right)
		|\partial_j u_\pm\rangle,
		\label{eq:QGT_definition}
	\end{equation}
	
	where $x^i=(\lambda_1,\lambda_2)$ denotes the
	deformation parameters.
	
	The quantum metric is the real part of this tensor:
	
	\begin{equation}
		g_{ij}^{(\pm)}
		=
		\operatorname{Re}Q_{ij}^{(\pm)}.
		\label{eq:quantum_metric_definition}
	\end{equation}
	
	We define the Berry connection and curvature by
	
	\begin{align}
		\mathcal{A}_i^{(\pm)}
		&=
		i\langle u_\pm|\partial_i u_\pm\rangle,
		\\
		F_{ij}^{(\pm)}
		&=
		\partial_i\mathcal{A}_j^{(\pm)}
		-\partial_j\mathcal{A}_i^{(\pm)}
		=
		-2\operatorname{Im}Q_{ij}^{(\pm)}.
		\label{eq:berry_curvature_definition}
	\end{align}
	
	\subsection{Quantum geometric tensor in polar coordinates}
	
	In polar coordinates $(\rho,\alpha)$, the eigenvectors
	in Eq.~\eqref{eq:eigenvectors} are independent of
	$\rho$. Therefore,
	
	\begin{equation}
		\partial_\rho|u_\pm\rangle=0.
	\end{equation}
	
	Moreover,
	
	\begin{equation}
		\partial_\alpha|u_\pm\rangle
		=
		\frac{1}{\sqrt{2}}
		\begin{pmatrix}
			ie^{i\alpha}\\
			0
		\end{pmatrix}.
	\end{equation}
	
	The relevant inner products are
	
	\begin{align}
		\langle u_\pm|\partial_\alpha u_\pm\rangle
		&=\frac{i}{2},
		\\
		\langle\partial_\alpha u_\pm|
		\partial_\alpha u_\pm\rangle
		&=\frac12.
	\end{align}
	
	It follows that
	
	\begin{equation}
		Q_{\alpha\alpha}^{(\pm)}
		=
		\frac12-\frac14
		=
		\frac14.
	\end{equation}
	
	Thus, the quantum geometric tensor in polar coordinates
	takes the form
	
	\begin{equation}
		Q^{(\pm)}
		=
		\begin{pmatrix}
			0&0\\
			0&\dfrac14
		\end{pmatrix}_{(\rho,\alpha)}.
		\label{eq:QGT_polar}
	\end{equation}
	
	The corresponding quantum line element is
	
	\begin{equation}
		ds_{\mathrm Q}^2
		=
		\frac14\,d\alpha^2.
		\label{eq:quantum_line_element}
	\end{equation}
	
	Within the two-level approximation, the instantaneous eigenvectors depend only on the deformation orientation $\alpha$; changing the deformation magnitude $\rho$ leaves their direction in the doublet space unchanged.
	
	\subsection{Quantum metric in Cartesian coordinates}
	
	Using
	
	\begin{equation}
		d\alpha
		=
		\frac{
			-\lambda_2\,d\lambda_1+
			\lambda_1\,d\lambda_2
		}{\rho^2},
	\end{equation}
	
	we obtain the quantum metric in the original
	deformation coordinates:
	
	\begin{equation}
		g^{(\pm)}
		=
		\frac{1}{4\rho^4}
		\begin{pmatrix}
			\lambda_2^2&-\lambda_1\lambda_2\\
			-\lambda_1\lambda_2&\lambda_1^2
		\end{pmatrix}.
		\label{eq:quantum_metric_cartesian}
	\end{equation}
	
	In particular,
	
	\begin{align}
		g_{11}^{(\pm)}
		&=
		\frac{\lambda_2^2}{4\rho^4},
		\\
		g_{22}^{(\pm)}
		&=
		\frac{\lambda_1^2}{4\rho^4},
		\\
		g_{12}^{(\pm)}
		&=
		g_{21}^{(\pm)}
		=
		-\frac{\lambda_1\lambda_2}{4\rho^4}.
	\end{align}
	
\begin{figure}[!htbp]
		\centering
		\includegraphics[width=\columnwidth]{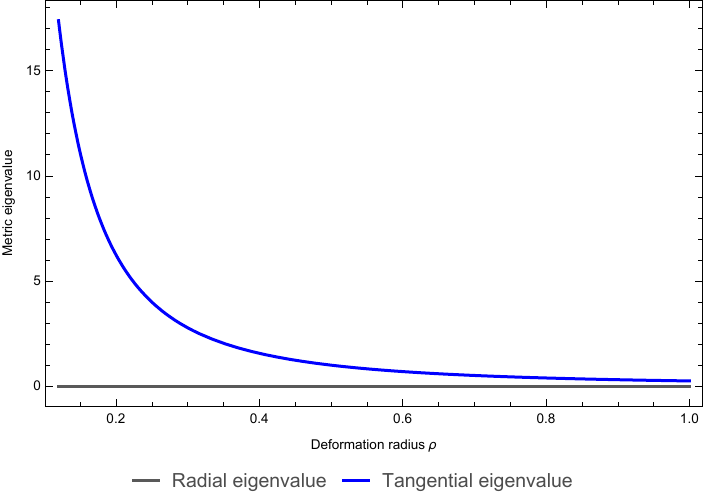}
		\caption{Eigenvalues of the quantum metric as functions of the deformation radius $\rho$. For $\rho>0$, the radial eigenvalue vanishes while the tangential eigenvalue is $1/(4\rho^2)$. The divergence as $\rho\to0$ reflects the breakdown of the nondegenerate eigenstate description at the conical degeneracy.}
		\label{fig:metric_eigenvalues}
	\end{figure}

	The metric is identical for the two branches. It has
	rank one away from the degeneracy and describes
	changes of the eigenstates along the angular direction
	in parameter space; its two eigenvalues are plotted in Fig.~\ref{fig:metric_eigenvalues}.
	
	\subsection{Berry connection and curvature}
	
	In polar coordinates, the Berry connection is
	
	\begin{equation}
		\mathcal{A}_\rho^{(\pm)}=0,
		\qquad
		\mathcal{A}_\alpha^{(\pm)}=-\frac12.
		\label{eq:berry_connection_polar}
	\end{equation}
	
	Since the connection is constant in these coordinates,
	the Berry curvature vanishes for $\rho>0$:
	
	\begin{equation}
		F_{\rho\alpha}^{(\pm)}=0.
		\label{eq:berry_curvature_polar}
	\end{equation}
	
	Equivalently, in Cartesian coordinates,
	
	\begin{equation}
		F_{\lambda_1\lambda_2}^{(\pm)}=0,
		\qquad \rho>0.
		\label{eq:berry_curvature_cartesian}
	\end{equation}
	
	The planar geometry has a simple local-to-global structure: the Berry curvature vanishes at every regular point, while the geometric phase is encoded in the holonomy around the excluded degeneracy at $\rho=0$. The eigenstate bundle is singular at this point, which carries the entire flux of the planar model.
	
	For a closed path that winds once around the
	degeneracy, the Berry phase is
	
	\begin{align}
		\gamma_\pm
		&=
		\oint\mathcal{A}_\alpha^{(\pm)}d\alpha
		\nonumber\\
		&=
		-\frac12\int_0^{2\pi}d\alpha
		\nonumber\\
		&=-\pi
		\quad (\mathrm{mod}\ 2\pi).
		\label{eq:berry_phase}
	\end{align}
	
	Thus, both branches acquire a nontrivial geometric phase equivalent to $\pi$ modulo $2\pi$. In the Bloch representation, the corresponding state vector traverses the equator once during a positively oriented control cycle.
	The phase can also be interpreted in terms of a
	singular Berry curvature concentrated at the
	degeneracy. With the orientation convention
	$(\lambda_1,\lambda_2)$, its distributional
	representation is
	
	\begin{equation}
		F_{\lambda_1\lambda_2}^{(\pm)}
		=
		-\pi\,
		\delta(\lambda_1)\delta(\lambda_2).
		\label{eq:singular_curvature}
	\end{equation}
	
	This distribution represents the singular Berry flux concentrated at the degeneracy and reproduces the $-\pi$ holonomy of a positively oriented loop.
	
	\subsection{Physical interpretation}
	
	The present two-level model therefore exhibits two
	distinct geometric properties. First, its quantum
	metric is nonzero and characterizes the sensitivity
	of the eigenstates to changes in the orientation of
	the quadrupolar deformation. Second, its Berry
	curvature vanishes away from the degeneracy, while
	closed paths enclosing the degeneracy acquire a
	nontrivial Berry phase.
	
	A smooth nonzero Berry curvature over a finite
	region of parameter space requires a third independent
	component of the effective field. Section~\ref{sec:weyl}
	provides such a component through the orbital Zeeman
	coupling and uses a static axial quadrupole to isolate
	the selected doublet from the $m=0$ state.
	
	\section{Weyl monopole from axial bias and orbital magnetic field}
	\label{sec:weyl}
	
	The planar degeneracy of Sec.~\ref{sec:quantum_geometry} can be embedded in a three-dimensional control space by adding a third Pauli component. In the present confined-particle model, this component has a direct orbital origin. A weak static axial quadrupole first separates the $m=0$ state from the $m=\pm1$ pair, and a magnetic field along the symmetry axis then lifts the degeneracy within that pair.
	
	\subsection{Axial-quadrupole isolation of the doublet}
	
	We introduce a fixed, dimensionless axial bias $\lambda_0$ with angular profile
	\begin{equation}
		f_0(\theta)=P_2(\cos\theta)
		=\frac12(3\cos^2\theta-1),
		\label{eq:f0}
	\end{equation}
	and consider the boundary
	\begin{equation}
		R(\theta,\phi)=R_0\left[1+\lambda_0 f_0(\theta)
		+\lambda_1 f_1(\theta,\phi)
		+\lambda_2 f_2(\theta,\phi)\right].
		\label{eq:weyl_boundary}
	\end{equation}
	All three profiles have zero angular average, so the enclosed volume is unchanged to first order. The axial bias is fixed during each control cycle, while $\lambda_1$ and $\lambda_2$ provide the two independently driven coordinates. We retain the projected Hamiltonian through first order in the shape amplitudes and the orbital field; mixed shape--field terms and the diamagnetic $B_z^2$ contribution enter the next-order refinement.
	
	In the ordered basis $\{|1,-1\rangle,|1,0\rangle,|1,+1\rangle\}$, the additional angular matrix is
	\begin{equation}
		A^{(0)}=\int d\Omega\,Y_{1m'}^*f_0Y_{1m}
		=\begin{pmatrix}
			-\frac15&0&0\\
			0&\frac25&0\\
			0&0&-\frac15
		\end{pmatrix},
		\label{eq:A0}
	\end{equation}
	which gives
	\begin{equation}
		V_0=-2E_{n1}A^{(0)}
		=\frac{2E_{n1}}5
		\begin{pmatrix}1&0&0\\0&-2&0\\0&0&1\end{pmatrix}.
		\label{eq:V0axial}
	\end{equation}
	Consequently, within the projected $l=1$ manifold, the axial bias shifts the $m=\pm1$ pair by $2E_{n1}\lambda_0/5$ and the $m=0$ state by $-4E_{n1}\lambda_0/5$. The pair-to-singlet separation is therefore
	\begin{equation}
		\Delta_{\rm sep}=\frac65E_{n1}|\lambda_0|.
		\label{eq:axial_separation}
	\end{equation}
	
	\subsection{Orbital Zeeman term and effective Weyl Hamiltonian}
	
	For a particle of charge $q$ in a uniform field $\mathbf B=B_z\hat{\mathbf z}$, minimal coupling in the symmetric gauge $\mathbf A=\frac12\mathbf B\times\mathbf r$ gives
	\begin{align}
		H(B_z)&=\frac{[\mathbf p-q\mathbf A]^2}{2m}+V\nonumber\\
		&=H(0)-\frac{qB_z}{2m}L_z
		+\frac{q^2B_z^2}{8m}(x^2+y^2).
		\label{eq:minimal_coupling_B}
	\end{align}
	We work in the weak-field regime $\eta_B=|qB_z|R_0^2/\hbar\ll1$, equivalently $\ell_B=\sqrt{\hbar/|qB_z|}\gg R_0$, and retain the leading orbital Zeeman contribution. The projected diamagnetic expectation is proportional to the identity within the $m=\pm1$ doublet; it shifts the doublet relative to $m=0$ and contributes to higher-order external-state dressing. We quantify $\eta_B$ for the illustrative control surface below. The analysis is performed in one fixed spin-projection sector, where the spin-Zeeman energy is a common scalar shift. The retained geometric control is therefore the orbital term. In the ordered $m=\pm1$ basis, it is $\Delta_B\sigma_z$, with
	\begin{equation}
		\Delta_B=\frac{q\hbar B_z}{2m}.
		\label{eq:DeltaB_definition}
	\end{equation}
	For an electron with $q=-e$, this convention gives $\Delta_B=-e\hbar B_z/(2m)$. If $m$ is interpreted as a conduction-band effective mass, the corresponding effective orbital magneton is $\mu_B^*=e\hbar/(2m)$, so that $\Delta_B=-\mu_B^*B_z$.
	
	Combining the axial bias, the two non-axial quadrupoles, and the orbital Zeeman term gives the projected three-state Hamiltonian
	\begin{align}
		H_{l=1}={}&E_{n1}I_3+\frac{2E_{n1}\lambda_0}{5}
		\begin{pmatrix}1&0&0\\0&-2&0\\0&0&1\end{pmatrix}\nonumber\\
		&+g\begin{pmatrix}
			0&0&\lambda_1+i\lambda_2\\
			0&0&0\\
			\lambda_1-i\lambda_2&0&0
		\end{pmatrix}\nonumber\\
		&+\Delta_B\begin{pmatrix}1&0&0\\0&0&0\\0&0&-1\end{pmatrix}.
		\label{eq:three_control_H}
	\end{align}
	The $m=0$ state remains decoupled at this order. Defining the shifted doublet center
	\begin{equation}
		E_\perp=E_{n1}\left(1+\frac25\lambda_0\right),
		\label{eq:Eperp}
	\end{equation}
	the reduced Hamiltonian becomes
	\begin{equation}
		H_{\rm W}=E_\perp I_2+
		g(\lambda_1\sigma_x-\lambda_2\sigma_y)
		+\Delta_B\sigma_z.
		\label{eq:HW}
	\end{equation}
	Its eigenvalues and the remaining $m=0$ level are
	\begin{equation}
		E_s=E_\perp+sD,\qquad
		E_{m=0}=E_{n1}\left(1-\frac45\lambda_0\right),
		\quad s=\pm1,
		\label{eq:weyl_energies}
	\end{equation}
	where
	\begin{equation}
		D=\sqrt{g^2(\lambda_1^2+\lambda_2^2)+\Delta_B^2}.
		\label{eq:Dweyl}
	\end{equation}
	The pair is isolated from the $m=0$ state provided $D<\Delta_{\rm sep}$, and it must also remain separated from all other radial and angular states. We will use a closed ellipsoid $D=D_*$ satisfying
	\begin{equation}
		D_*<\Delta_{\rm sep},\qquad
		D_*\ll\Delta_{\rm ext},
		\label{eq:weyl_isolation}
	\end{equation}
	where $\Delta_{\rm ext}$ denotes the minimum relevant separation from states outside the selected $l=1$ manifold. The external-state admixture criterion of Sec.~\ref{sec:external_coupling} must be small on this surface as well.
	
	Writing $H_{\rm W}-E_\perp I_2=\mathbf d\cdot\boldsymbol\sigma$ gives
	\begin{equation}
		\mathbf d=(g\lambda_1,-g\lambda_2,\Delta_B).
		\label{eq:weyl_dvector}
	\end{equation}
	The Jacobian of the map from the control coordinates $(\lambda_1,\lambda_2,\Delta_B)$ to $\mathbf d$ is
	\begin{equation}
		\det\left[\frac{\partial(d_x,d_y,d_z)}
		{\partial(\lambda_1,\lambda_2,\Delta_B)}\right]
		=-g^2\ne0.
		\label{eq:weyl_jacobian}
	\end{equation}
	Thus the degeneracy at $(\lambda_1,\lambda_2,\Delta_B)=(0,0,0)$ is an isolated linear Weyl point in the three-dimensional synthetic control space generated by the boundary-shape and orbital-field coordinates.
	
	\subsection{Quantum metric, Berry curvature, and Chern number}
	
	Let $x^i=(\lambda_1,\lambda_2,\Delta_B)$ and $\hat{\mathbf d}=\mathbf d/D$. For the two eigenbranches $s=\pm1$, the quantum metric and Berry curvature are
	\begin{align}
		g_{ij}^{(s)}&=\frac14\,\partial_i\hat{\mathbf d}
		\cdot\partial_j\hat{\mathbf d},\label{eq:weyl_metric_general}\\
		F_{ij}^{(s)}&=-\frac{s}{2}\,
		\hat{\mathbf d}\cdot
		(\partial_i\hat{\mathbf d}\times
		\partial_j\hat{\mathbf d}).
		\label{eq:weyl_curvature_general}
	\end{align}
	The metric can equivalently be written as
	\begin{equation}
		g_{ij}^{(s)}=\frac14\left[
		\frac{\partial_i\mathbf d\cdot\partial_j\mathbf d}{D^2}
		-\frac{(\mathbf d\cdot\partial_i\mathbf d)
			(\mathbf d\cdot\partial_j\mathbf d)}{D^4}
		\right],
		\label{eq:weyl_metric_compact}
	\end{equation}
	which is independent of the branch. Explicitly,
	{\small
		\begin{equation}
			g_{ij}=\frac{1}{4D^4}
			\begin{pmatrix}
				g^2(g^2\lambda_2^2+\Delta_B^2)&-g^4\lambda_1\lambda_2&-g^2\lambda_1\Delta_B\\
				-g^4\lambda_1\lambda_2&g^2(g^2\lambda_1^2+\Delta_B^2)&-g^2\lambda_2\Delta_B\\
				-g^2\lambda_1\Delta_B&-g^2\lambda_2\Delta_B&g^2(\lambda_1^2+\lambda_2^2)
			\end{pmatrix}.
			\label{eq:weyl_metric_matrix}
		\end{equation}
	}
	For $D>0$, this metric has rank two; the radial direction in control space is a null direction because scaling all three coordinates leaves the eigenvectors unchanged. On any two-coordinate slice with coordinates $x^a,x^b$, the pure-state two-level geometry also satisfies $\det[g_{ij}]_{i,j=a,b}=(F_{ab}/2)^2$, providing a useful consistency check between the metric and curvature.
	
	The nonzero Berry-curvature components for the upper branch are
	\begin{align}
		F_{\lambda_1\lambda_2}^{(+)}&=
		\frac{g^2\Delta_B}{2D^3},\nonumber\\
		F_{\lambda_1\Delta_B}^{(+)}&=
		-\frac{g^2\lambda_2}{2D^3},\nonumber\\
		F_{\lambda_2\Delta_B}^{(+)}&=
		\frac{g^2\lambda_1}{2D^3},
		\label{eq:weyl_curvature_components}
	\end{align}
	and the lower-branch curvature has the opposite sign. For a dimensionally homogeneous vector representation, introduce the energy-valued control coordinates
	\begin{align}
		u_1&=g\lambda_1,\qquad u_2=g\lambda_2,\qquad u_3=\Delta_B,\nonumber\\
		D&=\sqrt{u_1^2+u_2^2+u_3^2}.
		\label{eq:weyl_rescaled_coordinates}
	\end{align}
	In the same coordinates the metric takes the isotropic form
	\begin{equation}
		g_{ab}^{(s)}=\frac14\left(\frac{\delta_{ab}}{D^2}-\frac{u_au_b}{D^4}\right),
		\qquad a,b=1,2,3,
		\label{eq:weyl_metric_rescaled}
	\end{equation}
	which makes its rank-two character and null radial direction explicit. In these coordinates the Berry-curvature pseudovector of the upper branch is
	\begin{equation}
		\boldsymbol{\mathcal B}_{u}^{(+)}
		=\frac{1}{2D^3}(u_1,u_2,u_3),
		\qquad
		\boldsymbol{\mathcal B}_{u}^{(-)}=-\boldsymbol{\mathcal B}_{u}^{(+)}.
		\label{eq:weyl_monopole_field}
	\end{equation}
	It is radial and has the field of a monopole in the rescaled synthetic control space. The curvature is smooth and nonzero away from the node, as expected for a two-level degeneracy enclosed in a three-dimensional parameter manifold \cite{XiaoChangNiu2010}.
	
	The ellipsoid $\mathcal S_{D_*}:D=D_*$ in $(\lambda_1,\lambda_2,\Delta_B)$ becomes a sphere $u_1^2+u_2^2+u_3^2=D_*^2$ in the rescaled coordinates. Since the coordinate transformation has positive Jacobian $g^2$, it preserves orientation. With the outward orientation in $(u_1,u_2,u_3)$, the Chern numbers are
	\begin{align}
		C_s&=\frac{1}{2\pi}\oint_{\mathcal S_{D_*}}
		\frac12\epsilon_{abc}F_{u_bu_c}^{(s)}dS_a,\nonumber\\
		C_+&=+1,\qquad C_-=-1.
		\label{eq:weyl_chern}
	\end{align}
	Here the control coordinate is the energy $\Delta_B$. If the surface is instead oriented using the laboratory field $B_z$, the sign is multiplied by $\operatorname{sgn}(q)$ because $\Delta_B=q\hbar B_z/(2m)$. In particular, for an electron the upper-branch Chern number is $-1$ with the coordinate orientation $(\lambda_1,\lambda_2,B_z)$.
	
	For a circular loop at fixed $\rho$ and fixed $\Delta_B$,
	\begin{equation}
		\lambda_1=\rho\cos\alpha,\qquad
		\lambda_2=\rho\sin\alpha,
		\qquad 0\leq\alpha<2\pi,
		\label{eq:weyl_latitude_loop}
	\end{equation}
	let $D_0=\sqrt{g^2\rho^2+\Delta_B^2}$. The Berry phases are
	\begin{equation}
		\gamma_s=s\pi\left(1-\frac{\Delta_B}{D_0}\right)
		\quad (\mathrm{mod}\ 2\pi).
		\label{eq:weyl_berry_phase}
	\end{equation}
	At zero field this reduces to $\pi$ modulo $2\pi$, as in Sec.~\ref{sec:quantum_geometry}; at finite field it is continuously tunable.
	
	The location and linear charge of the node have a symmetry interpretation. At $B_z=0$ and $\lambda_1=\lambda_2=0$, the biased confinement is axially symmetric, so the $m=+1$ and $m=-1$ states remain degenerate. Within this doublet, time reversal is represented by $\mathcal T=\sigma_xK$; it leaves $\sigma_x$ and $\sigma_y$ invariant and changes the sign of $\sigma_z$. Thus a zero-field $\sigma_z$ splitting is forbidden, while the orbital field supplies the third component. For integer orbital angular momentum, axial symmetry and the $m\leftrightarrow-m$ pairing generate this degeneracy. The nonzero Jacobian in Eq.~\eqref{eq:weyl_jacobian} fixes the unit monopole charge. This charge is invariant under continuous corrections that preserve the gap on $\mathcal S_{D_*}$.
	
	\subsection{Illustrative isolation and external-state admixture}
	
	We verify doublet isolation quantitatively by evaluating the first-order external-state admixture for $n=1$, $l=1$. We choose $\lambda_0=0.03$ and the conservative control surface $D_*=0.1\Delta_{\rm sep}$; throughout this surface, the gap to the $m=0$ level is at least $0.9\Delta_{\rm sep}$. Since $g=4E_{11}/5$, the corresponding ellipsoid has
	\begin{align}
		\Delta_{\rm sep}&=0.036E_{11},\qquad
		D_*=0.0036E_{11},\nonumber\\
		\rho_{\max}&=\frac{D_*}{g}=0.0045.
		\label{eq:weyl_numerical_parameters}
	\end{align}
	At the poles of this ellipsoid, $|\Delta_B|=D_*$. For the first $l=1$ radial root, $\beta_{11}\simeq4.4934$. The corresponding dimensionless magnetic field is $\eta_B=|qB_z|R_0^2/\hbar=\beta_{11}^2D_*/E_{11}\simeq0.073$, or $\ell_B/R_0\simeq3.71$. The resulting $\eta_B$ places the example in the weak-field regime used for the leading orbital-Zeeman expansion; the diamagnetic contribution provides the next systematic correction in a device-specific evaluation.
	For an excited doublet eigenstate $|u_s\rangle=\sum_{m=\pm1}c_m^{(s)}|1,1,m\rangle$, the truncated estimate is obtained from
	\begin{multline}
		\mathcal M_s^2=\sum_{\substack{n'\leq N,\,l'=1,3\\(n',l')\ne(1,1)}}\sum_{m'}
		\Bigg|\frac{-2\beta_{n'l'}\beta_{11}}
		{\beta_{11}^2-\beta_{n'l'}^2}
		\sum_{m=\pm1}c_m^{(s)}\\
		\times\sum_{j=0}^2\lambda_j
		A^{(j)}_{n'l'm';11m}\Bigg|^2.
		\label{eq:weyl_Ms_sum}
	\end{multline}
	where $\lambda_j=(\lambda_0,\lambda_1,\lambda_2)$ and
	\begin{align}
		A^{(j)}_{n'l'm';11m}&=\int d\Omega\,Y_{l'm'}^*(\theta,\phi)
		f_j(\theta,\phi)Y_{1m}(\theta,\phi),\nonumber\\
		&\hspace{1em}j=0,1,2.
	\end{align}
	The denominators in this first-order estimate are the spherical-well energy differences. Mixed shape--field terms of order $\lambda_j\Delta_B$ and the diamagnetic $B_z^2$ term enter the next perturbative order. The ground-state estimate is obtained analogously from $(n_0,l,m)=(1,0,0)$ with final angular momentum $l'=2$. A grid scan over the ellipsoid and radial roots up to $n'=80$ gives
	\begin{align}
		\max_{\mathcal S_{D_*}}\mathcal M_+&\simeq0.03516,\nonumber\\
		\max_{\mathcal S_{D_*}}\mathcal M_-&\simeq0.03125,\nonumber\\
		\mathcal M_g&\simeq0.02789.
		\label{eq:weyl_mixing_numbers}
	\end{align}
	For transparency, Table~\ref{tab:weyl_mixing_convergence} compares the radial cutoffs $n'\leq40$ and $n'\leq80$. The angular scan uses a $25\times48$ grid on the ellipsoid, and all allowed magnetic sublevels for $l'=1,3$ (or $l'=2$ for the ground state) are included. The reported $\mathcal M$ values are norms of first-order correction amplitudes; their squares give the corresponding leading external-state weights: $9.76\times10^{-4}$, $1.24\times10^{-3}$, and $7.78\times10^{-4}$ for the lower branch, upper branch, and ground state, respectively. Increasing the radial cutoff from $n'\leq40$ to $n'\leq80$ changes the norms by less than $0.7\%$. This convergence and the sub-five-percent admixture norms establish perturbative control for the illustrative parameter set. The device-screening, external-state-admixture, and Gauss--Hermite noise-integration scripts implement the numerical procedures described here; the noise maps use 20-point Gauss--Hermite quadrature in each normalized Gaussian variable, and the external-state sums are reported for radial cutoffs $n'\leq40$ and $n'\leq80$. 
	\begin{table}[!t]
		\caption{Convergence of the first-order external-state admixture norms for the illustrative Weyl control surface.}
		\label{tab:weyl_mixing_convergence}
		\begin{ruledtabular}
			\begin{tabular}{c c c c}
				Radial cutoff & $\mathcal M_-$ & $\mathcal M_+$ & $\mathcal M_g$ \\
				\hline
				$n'\leq40$ & 0.03105 & 0.03493 & 0.02773 \\
				$n'\leq80$ & 0.03125 & 0.03516 & 0.02789 \\
			\end{tabular}
		\end{ruledtabular}
	\end{table}
	
\begin{figure*}[!t]
		\centering
		\includegraphics[width=0.78\textwidth]{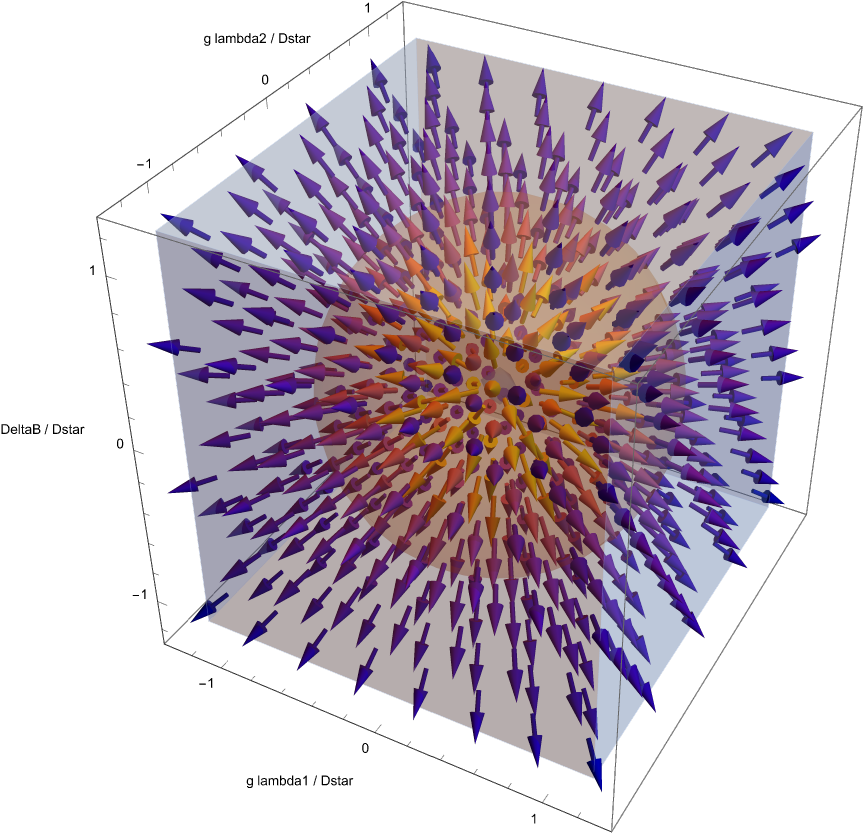}
		\caption{Berry-curvature pseudovector of the upper doublet branch in the synthetic control space. The axes are the dimensionless rescaled coordinates $\tilde{\mathbf u}=(g\lambda_1,g\lambda_2,\Delta_B)/D_*$, in which the control ellipsoid $D=D_*$ becomes a unit sphere. The curvature field is radial and carries flux $2\pi$ through this positively oriented surface, giving the Chern number $C_+=+1$. The vector field is sampled on the punctured control space, displaying the monopole singularity at the origin.}
		\label{fig:weyl_curvature_field}
	\end{figure*}

	Figure~\ref{fig:weyl_curvature_field} visualizes the Berry-curvature monopole and the closed control surface used to obtain its Chern number.
	
	\section{Acoustic driving and forced response}
	\label{sec:acoustic_drive}
	
	We now connect the two time-dependent deformation parameters to an effective mechanical description. Unless stated otherwise, the formulas in this section and in the following zero-field Floquet section describe the baseline case $\lambda_0=0$ and $B_z=0$. In the Weyl extension, the axial coordinate $\lambda_0$ is a fixed static bias, while the same two acoustic modes control $\lambda_1(t)$ and $\lambda_2(t)$. Acoustic strain modulation and its optical sidebands have been demonstrated in semiconductor quantum dots using surface acoustic waves \cite{Metcalfe2010}; here we use two independently controlled quadrupolar coordinates to steer the confined-state geometry. Let the displacement field be expanded in two mode profiles,
	\begin{equation}
		\mathbf u(\mathbf r,t)=\lambda_1(t)\mathbf U_1(\mathbf r)+\lambda_2(t)\mathbf U_2(\mathbf r),
		\label{eq:mode_expansion}
	\end{equation}
	where the mode profiles are normalized so that their radial displacement at the undeformed boundary satisfies
	\begin{equation}
		\mathbf U_j(R_0,\theta,\phi)\cdot\hat{\mathbf r}=R_0 f_j(\theta,\phi),\qquad j=1,2.
		\label{eq:mode_boundary_normalization}
	\end{equation}
	With this normalization, the surface displacement is precisely the quadrupolar displacement used in Eq.~\eqref{eq:normal_displacement}. We represent the mechanical-to-electronic interface coupling by taking the confining boundary to follow the normal elastic displacement; the corresponding transfer function is a device-specific input set by the microscopic confinement and interface structure.
	
	For dimensionless generalized coordinates $\lambda_j$, we define the effective modal mass by
	\begin{equation}
		M_j=\frac{1}{R_0^2}\int d^3r\,\rho_{\rm m}(\mathbf r)|\mathbf U_j(\mathbf r)|^2,
		\label{eq:modal_mass}
	\end{equation}
	where $\rho_{\rm m}$ is the mass density. After choosing mass-orthogonal mode profiles (or diagonalizing the modal mass and stiffness matrices), the corresponding mechanical energy is
	\begin{equation}
		E_{\rm ac}=\sum_{j=1}^2\frac{M_jR_0^2}{2}\left[\dot\lambda_j^2+\omega_j^2\lambda_j^2\right].
		\label{eq:acoustic_energy}
	\end{equation}
	The factor $R_0^2$ is required because the generalized coordinates are dimensionless. The masses $M_j$ therefore retain their usual units of mass.
	
	We model each coordinate as an independently driven damped oscillator:
	\begin{equation}
		\ddot\lambda_j+2\Gamma_j\dot\lambda_j+\omega_j^2\lambda_j
		=\mathcal F_j\cos(\Omega t+\phi_j),
		\label{eq:forced_modes}
	\end{equation}
	where $\mathcal F_j$ has units of inverse time squared, $\Gamma_j$ is the damping rate, and $\Omega$ is the common drive frequency. The steady-state response is
	\begin{equation}
		\lambda_j(t)=A_j\cos(\Omega t+\phi_j-\delta_j),
		\label{eq:steady_response}
	\end{equation}
	with
	\begin{align}
		A_j&=\frac{\mathcal F_j}{\sqrt{(\omega_j^2-\Omega^2)^2+4\Gamma_j^2\Omega^2}},\label{eq:mode_amplitude}\\
		\delta_j&=\operatorname{atan2}(2\Gamma_j\Omega,\omega_j^2-\Omega^2).\label{eq:mode_phase_lag}
	\end{align}
	Here $\operatorname{atan2}(y,x)$ denotes the phase of $x+iy$.
	
	An exact circular response of radius $A$,
	\begin{equation}
		\lambda_1(t)=A\cos(\Omega t),\qquad
		\lambda_2(t)=A\sin(\Omega t),
		\label{eq:circular_response}
	\end{equation}
	can be engineered within this independent-mode model by choosing
	\begin{align}
		\mathcal F_j&=A\sqrt{(\omega_j^2-\Omega^2)^2+4\Gamma_j^2\Omega^2},\label{eq:drive_amplitude_choice}\\
		\phi_1&=\delta_1,\qquad
		\phi_2=\delta_2-\frac{\pi}{2}.\label{eq:drive_phase_choice}
	\end{align}
	Independent control of the two drive amplitudes and phases produces the circular response for arbitrary (including detuned) bare mode frequencies. This identifies the mechanical control targets for a device implementation: two independently addressable quadrupolar modes with calibrated amplitude and phase.
	
	Substituting Eq.~\eqref{eq:circular_response} into the quantum Hamiltonian gives
	\begin{align}
		H_2(t)&=E_{n1}I_2+\Delta_0\left[\cos(\Omega t)\sigma_x
		-\sin(\Omega t)\sigma_y\right],\nonumber\\
		\Delta_0&=gA.
		\label{eq:driven_H2}
	\end{align}
	The time-averaged mechanical energy and dissipated power are
	\begin{align}
		\overline E_{\rm ac}&=\sum_{j=1}^2\frac{M_jR_0^2A_j^2}{4}(\Omega^2+\omega_j^2),\label{eq:average_acoustic_energy}\\
		\overline P_{\rm diss}&=\sum_{j=1}^2M_jR_0^2\Gamma_j\Omega^2A_j^2.\label{eq:average_dissipated_power}
	\end{align}
	For two identical modes with $M_1=M_2=M_{\rm eff}$, $\omega_1=\omega_2=\omega_{\rm m}$, and equal amplitude $A$, this reduces to
	\begin{equation}
		\overline E_{\rm ac}=\frac{M_{\rm eff}R_0^2A^2}{2}(\Omega^2+\omega_{\rm m}^2),
	\end{equation}
	so that
	\begin{equation}
		\Delta_0=g\sqrt{\frac{2\overline E_{\rm ac}}{M_{\rm eff}R_0^2(\Omega^2+\omega_{\rm m}^2)}}.
		\label{eq:gap_from_acoustic_energy}
	\end{equation}
	This last relation applies only to the symmetric two-mode case just specified.
	
\begin{figure*}[!t]
		\centering
		\includegraphics[width=0.92\textwidth]{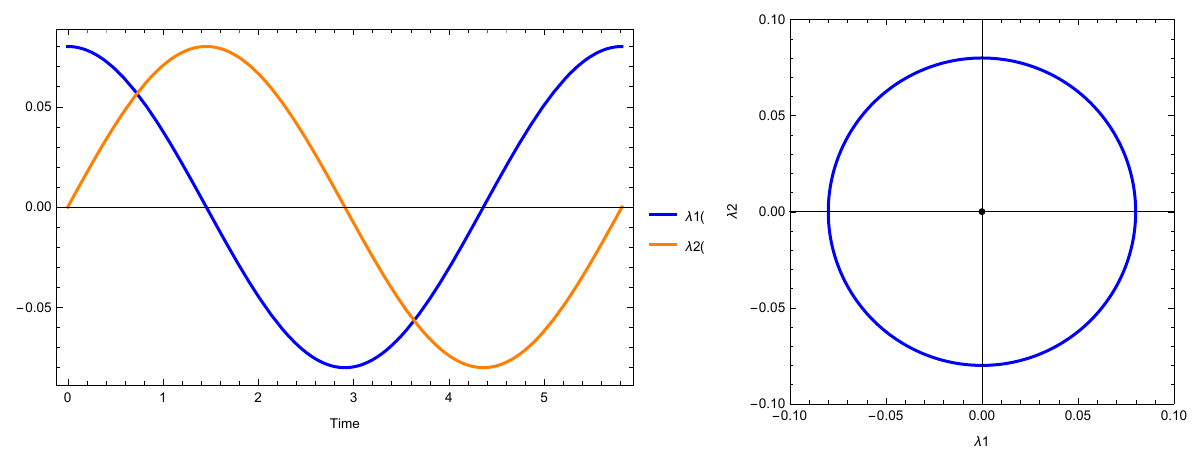}
		\caption{Steady-state response of two independently driven acoustic coordinates. The left panel shows the time dependence $\lambda_1(t)=A\cos(\Omega t)$ and $\lambda_2(t)=A\sin(\Omega t)$ over one drive period; the right panel shows the resulting circular trajectory in deformation-parameter space. The illustrative parameters use detuned modal frequencies and different damping rates, with the drive amplitudes and phases adjusted according to Eqs.~(\ref{eq:drive_amplitude_choice}) and (\ref{eq:drive_phase_choice}).}
		\label{fig:acoustic_forced_response}
	\end{figure*}

	A departure from a circular trajectory can be represented, for example, by
	\begin{equation}
		\lambda_1=A_1\cos(\Omega t),\qquad
		\lambda_2=A_2\sin(\Omega t+\epsilon).
		\label{eq:elliptic_response}
	\end{equation}
	For $A_1A_2\cos\epsilon\ne0$, this trajectory encloses the origin, with winding orientation fixed by the sign of $A_1A_2\cos\epsilon$. A single winding therefore retains the Berry phase $\pi$ modulo $2\pi$. We use the circular protocol below because it additionally keeps the instantaneous gap constant and admits an exact Floquet solution. The resulting two-coordinate response is shown in Fig.~\ref{fig:acoustic_forced_response}.
	
	\section{Exact rotating-frame and Floquet dynamics}
	\label{sec:floquet}
	
\begin{figure}[t]
		\centering
		\includegraphics[width=\columnwidth]{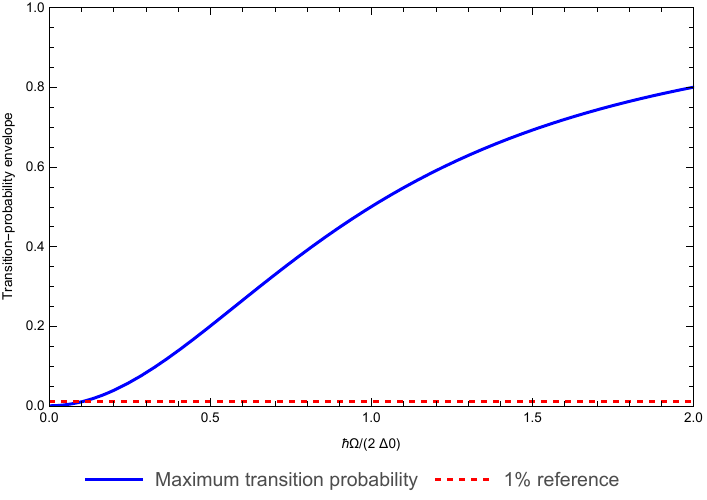}
		\caption{Upper envelope of the nonadiabatic transition probability for the circularly driven two-level system, plotted against $x=\hbar\Omega/(2\Delta_0)$. The curve is $P_{\rm max}=x^2/(1+x^2)$; the dashed horizontal line marks the illustrative $1\%$ reference level. Nonadiabatic transitions are suppressed for $x\ll1$.}
		\label{fig:adiabaticity}
	\end{figure}

	For the circular response, the Hamiltonian is given by Eq.~\eqref{eq:driven_H2}. Introduce the unitary transformation
	\begin{equation}
		U(t)=\exp\left(\frac{i\Omega t}{2}\sigma_z\right),\qquad |\psi(t)\rangle=U(t)|\chi(t)\rangle.
		\label{eq:rotating_transformation}
	\end{equation}
	The Schrödinger equation in the rotating frame is governed by the time-independent Hamiltonian
	\begin{equation}
		H_{\rm rot}=E_{n1}I_2+\Delta_0\sigma_x+\frac{\hbar\Omega}{2}\sigma_z.
		\label{eq:rotating_Hamiltonian}
	\end{equation}
	Defining
	\begin{equation}
		\varepsilon=\sqrt{\Delta_0^2+\left(\frac{\hbar\Omega}{2}\right)^2},
		\label{eq:epsilon_floquet}
	\end{equation}
	the exact evolution operator is
	\begin{align}
		U_{\rm rot}(t)=e^{-iE_{n1}t/\hbar}\bigg[&\cos\left(\frac{\varepsilon t}{\hbar}\right)I_2\nonumber\\
		&-\frac{i}{\varepsilon}\sin\left(\frac{\varepsilon t}{\hbar}\right)
		\left(\Delta_0\sigma_x+\frac{\hbar\Omega}{2}\sigma_z\right)\bigg].
		\label{eq:rotating_evolution}
	\end{align}
	For an initial state in one instantaneous eigenbranch at $t=0$, the probability of finding the opposite instantaneous branch at time $t$ is
	\begin{equation}
		P_{+\rightarrow-}(t)=\frac{(\hbar\Omega/2)^2}{\varepsilon^2}
		\sin^2\left(\frac{\varepsilon t}{\hbar}\right).
		\label{eq:nonadiabatic_probability}
	\end{equation}
	A sufficient adiabatic regime is therefore
	\begin{equation}
		\hbar\Omega\ll 2\Delta_0.
		\label{eq:adiabatic_condition}
	\end{equation}
	The dependence of the maximum transition probability on the dimensionless drive rate is displayed in Fig.~\ref{fig:adiabaticity}.
	
	To construct periodic Floquet modes, define an angle $\vartheta$ through
	\begin{equation}
		\cos\vartheta=\frac{\hbar\Omega}{2\varepsilon},\qquad
		\sin\vartheta=\frac{\Delta_0}{\varepsilon}.
		\label{eq:floquet_angle}
	\end{equation}
	The normalized eigenvectors of the rotating-frame Hamiltonian, with the common energy $E_{n1}$ removed, are
	\begin{equation}
		|v_+\rangle=\begin{pmatrix}\cos(\vartheta/2)\\\sin(\vartheta/2)\end{pmatrix},\qquad
		|v_-\rangle=\begin{pmatrix}-\sin(\vartheta/2)\\\cos(\vartheta/2)\end{pmatrix}.
		\label{eq:rotating_eigenvectors}
	\end{equation}
	The exact laboratory-frame solutions are
	\begin{equation}
		|\psi_s(t)\rangle=e^{-i(E_{n1}+s\varepsilon)t/\hbar}U(t)|v_s\rangle,\qquad s=\pm1.
		\label{eq:lab_solutions}
	\end{equation}
	Writing $|\psi_s(t)\rangle=e^{-i\mu_st/\hbar}|u_s(t)\rangle$ with periodic Floquet modes gives
	\begin{align}
		|u_s(t)\rangle&=e^{i\Omega t/2}U(t)|v_s\rangle
		=\begin{pmatrix}e^{i\Omega t}v_{s,-}\\v_{s,+}\end{pmatrix},\label{eq:floquet_modes}\\
		\mu_s&=E_{n1}+s\varepsilon+\frac{\hbar\Omega}{2}.\label{eq:quasienergies}
	\end{align}
	The quasienergies are defined modulo $\hbar\Omega$; Eq.~\eqref{eq:quasienergies} corresponds to the periodic-mode convention in Eq.~\eqref{eq:floquet_modes}. The shift $+\hbar\Omega/2$ is required because $U(t)$ is antiperiodic over one drive period, whereas the Floquet modes are chosen to be periodic.
	
	\section{Optical response and Floquet sidebands}
	\label{sec:optical_response}
	
	We consider optical transitions from an unperturbed $s$-wave ground state
	\begin{equation}
		|g\rangle=|n_0,0,0\rangle,\qquad E_g=E_{n_0,0},
		\label{eq:optical_ground}
	\end{equation}
	to the two states spanning the reduced $l=1$ subspace. We evaluate the leading optical matrix elements using the unperturbed ground and excited states. Their accuracy is quantified by the drive-induced state-dressing measures introduced in Sec.~\ref{sec:external_coupling}; the small admixture values found for the Weyl control surface support this leading-order optical description. Let $R_{n1}(r)$ and $R_{n_0,0}(r)$ denote normalized radial wave functions, with $\int_0^{R_0}r^2|R_{nl}(r)|^2dr=1$, and define
	\begin{equation}
		\mathcal R_{nn_0}=\int_0^{R_0}dr\,r^3R_{n1}(r)R_{n_0,0}(r).
		\label{eq:radial_dipole_integral}
	\end{equation}
	For an in-plane polarization $\mathbf e=(e_x,e_y,0)$ and dipole operator $\mathbf d=q\mathbf r$, the dipole matrix elements in the ordered basis $|n,1,-1\rangle$, $|n,1,+1\rangle$ are
	\begin{align}
		d_-&=\langle n,1,-1|\mathbf e\cdot\mathbf d|g\rangle
		=\frac{q\mathcal R_{nn_0}}{\sqrt6}(e_x+ie_y),\label{eq:d_minus}\\
		d_+&=\langle n,1,+1|\mathbf e\cdot\mathbf d|g\rangle
		=\frac{q\mathcal R_{nn_0}}{\sqrt6}(-e_x+ie_y).\label{eq:d_plus}
	\end{align}
	The signs follow from the standard Condon--Shortley convention for spherical harmonics. Linear polarization generally addresses both components, whereas the two circular polarizations select opposite angular-momentum components.
	
	The transitions in Eqs.~\eqref{eq:d_minus}--\eqref{eq:d_plus} are intraband transitions within the conduction band. For the representative device-screening parameters $m^*=0.05m_0$ and $R_0=10\,\mathrm{nm}$, choosing the lowest $s$-like state ($n_0=1$, $l=0$, with $\beta_{10}=\pi$) and the lowest $p$-like manifold ($n=1$, $l=1$, with $\beta_{11}=4.4934$) gives
	\begin{equation}
		\Delta E_{sp}^*=E_{11}^*-E_{10}^*
		=\frac{\hbar^2(\beta_{11}^2-\pi^2)}{2m^*R_0^2}
		\simeq78.65\,\mathrm{meV}.
		\label{eq:intraband_transition_energy}
	\end{equation}
	This corresponds to an intraband resonance near $19.0\,\mathrm{THz}$ (free-space wavelength approximately $15.8\,\mu\mathrm{m}$), i.e. a mid-infrared transition in the idealized single-electron benchmark. It is distinct from the near-infrared interband exciton transitions measured in SAW photoluminescence experiments such as Ref.~\cite{Metcalfe2010}. An implementation of the present optical readout therefore calls for intraband mid-infrared spectroscopy of a charged dot; an interband photoluminescence implementation would require an additional multiband electron--hole and excitonic calculation.
	
	The transition amplitude to Floquet mode $s$ is
	\begin{equation}
		M_s(t)=\langle u_s(t)|\mathbf e\cdot\mathbf d|g\rangle
		=v_{s,-}^*d_-e^{-i\Omega t}+v_{s,+}^*d_+.
		\label{eq:floquet_dipole_amplitude}
	\end{equation}
	Thus, with $M_s(t)=\sum_kM_{s,k}e^{ik\Omega t}$, only $k=-1,0$ occur:
	\begin{equation}
		M_{s,-1}=v_{s,-}^*d_-,\qquad M_{s,0}=v_{s,+}^*d_+.
		\label{eq:floquet_fourier_components}
	\end{equation}
	The corresponding spectral weights are
	\begin{align}
		W_{+,-1}&=\cos^2(\vartheta/2)|d_-|^2,&
		W_{+,0}&=\sin^2(\vartheta/2)|d_+|^2,\label{eq:weights_plus}\\
		W_{-,-1}&=\sin^2(\vartheta/2)|d_-|^2,&
		W_{-,0}&=\cos^2(\vartheta/2)|d_+|^2.\label{eq:weights_minus}
	\end{align}
	They obey the sum rule
	\begin{equation}
		\sum_{s=\pm1}\sum_{k=-1,0}W_{s,k}=|d_-|^2+|d_+|^2.
		\label{eq:optical_weight_sum}
	\end{equation}
	
	For the Fourier convention in Eq.~\eqref{eq:floquet_fourier_components}, the optical resonance frequencies are
	\begin{equation}
		\omega_{s,k}=\frac{\mu_s-E_g}{\hbar}+k\Omega
		=\frac{E_{n1}-E_g+s\varepsilon}{\hbar}+\frac{\Omega}{2}+k\Omega.
		\label{eq:optical_resonance_general}
	\end{equation}
	In particular,
	\begin{align}
		\omega_{s,-1}&=\frac{E_{n1}-E_g+s\varepsilon}{\hbar}-\frac{\Omega}{2},\nonumber\\
		\omega_{s,0}&=\frac{E_{n1}-E_g+s\varepsilon}{\hbar}+\frac{\Omega}{2}.
		\label{eq:optical_resonance_lines}
	\end{align}
	These two components are the Floquet sidebands associated with each quasienergy branch. The explicit line positions are invariant under a simultaneous Floquet-zone relabeling of $\mu_s$ and the Fourier index $k$.
	
	For an ensemble of independent dots with number density $N$ and a phenomenological homogeneous linewidth $\Gamma$, the near-resonant absorptive response in the rotating-wave approximation can be written as
	\begin{equation}
		\chi''(\omega)=\frac{N}{\varepsilon_0\hbar}
		\sum_{s=\pm1}\sum_{k=-1,0}
		W_{s,k}\frac{\Gamma}{(\omega-\omega_{s,k})^2+\Gamma^2}.
		\label{eq:chi_imaginary}
	\end{equation}
	For a single dot, Eq.~\eqref{eq:chi_imaginary} is interpreted as the dipole polarizability; for an ensemble, it gives the bulk susceptibility. The displayed absorptive response is the rotating-wave, weak-probe result for independent transitions with a frequency-independent phenomenological linewidth. In the weak-absorption limit, the absorption coefficient is approximately $\alpha_{\rm opt}(\omega)\simeq\omega\chi''(\omega)/(n_rc)$, where $n_r$ is the refractive index.
	
\begin{figure}[!htbp]
		\centering
		\includegraphics[width=\columnwidth]{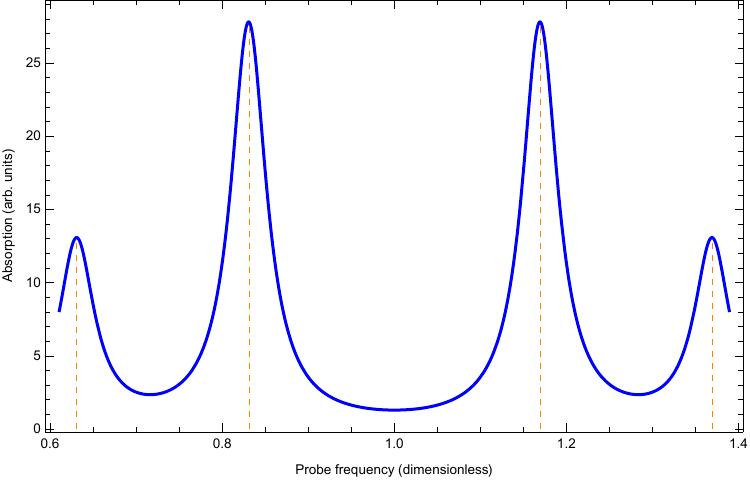}
		\caption{Illustrative Floquet optical spectrum obtained from the four resonance components of the two quasienergy branches. The line positions and relative weights follow Eqs.~(\ref{eq:optical_resonance_lines}) and (\ref{eq:weights_plus})--(\ref{eq:weights_minus}), with equal bare dipole strengths and a common Lorentzian linewidth. The dimensionless parameters specify a reproducible representative spectrum for the effective model.}
		\label{fig:floquet_optical_spectrum}
	\end{figure}

	Several limits provide useful checks. As $\Omega\to0$, the two sidebands within each branch merge and their combined weight tends to $(|d_-|^2+|d_+|^2)/2$. As $\Delta_0\to0$, the Floquet mixing vanishes and the spectrum reduces to the uncoupled transitions. In the adiabatic regime, $\hbar\Omega\ll2\Delta_0$, the two mixing factors approach $1/2$. These limits also make clear that the sideband intensities encode the driven-state composition, while the Berry phase itself requires a phase-sensitive measurement. The resulting four-line spectrum is illustrated in Fig.~\ref{fig:floquet_optical_spectrum}.
	
	\section{Magneto-acoustic Floquet response and optical readout}
	\label{sec:magnetofloquet}
	
	We now combine the circular acoustic trajectory of Sec.~\ref{sec:acoustic_drive} with the isolated, magnetically biased doublet of Sec.~\ref{sec:weyl}. The static axial bias $\lambda_0$ is absorbed into the doublet center $E_\perp$, and the orbital splitting $\Delta_B$ is held constant during a drive cycle. For
	\begin{equation}
		\lambda_1(t)=A\cos(\Omega t),\qquad
		\lambda_2(t)=A\sin(\Omega t),\qquad
		\Delta_0=gA,
		\label{eq:magneto_circular_drive}
	\end{equation}
	the driven Hamiltonian is
	\begin{equation}
		H_B(t)=E_\perp I_2+
		\Delta_0[\cos(\Omega t)\sigma_x-
		\sin(\Omega t)\sigma_y]+
		\Delta_B\sigma_z.
		\label{eq:magneto_driven_H}
	\end{equation}
	
	Using the same rotating transformation as in Eq.~\eqref{eq:rotating_transformation}, the time-independent Hamiltonian becomes
	\begin{equation}
		H_{\rm rot}^{(B)}=E_\perp I_2+
		\Delta_0\sigma_x+
		\left(\Delta_B+\frac{\hbar\Omega}{2}\right)\sigma_z.
		\label{eq:magneto_rotating_H}
	\end{equation}
	Define
	\begin{equation}
		\varepsilon_B=\sqrt{\Delta_0^2+
			\left(\Delta_B+\frac{\hbar\Omega}{2}\right)^2},
		\qquad
		D_0=\sqrt{\Delta_0^2+\Delta_B^2}.
		\label{eq:magneto_epsilon}
	\end{equation}
	The exact evolution operator follows from Eq.~\eqref{eq:rotating_evolution} by replacing $E_{n1}$ with $E_\perp$ and $\varepsilon$ with $\varepsilon_B$. The normalized rotating-frame eigenvectors are again
	\begin{equation}
		|v_+^{(B)}\rangle=\begin{pmatrix}
			\cos(\vartheta_B/2)\\
			\sin(\vartheta_B/2)
		\end{pmatrix},\qquad
		|v_-^{(B)}\rangle=\begin{pmatrix}
			-\sin(\vartheta_B/2)\\
			\cos(\vartheta_B/2)
		\end{pmatrix},
		\label{eq:magneto_floquet_vectors}
	\end{equation}
	where
	\begin{equation}
		\cos\vartheta_B=\frac{\Delta_B+\hbar\Omega/2}{\varepsilon_B},
		\qquad
		\sin\vartheta_B=\frac{\Delta_0}{\varepsilon_B}.
		\label{eq:magneto_floquet_angle}
	\end{equation}
	The quasienergies in the periodic-mode convention are
	\begin{equation}
		\mu_s^{(B)}=E_\perp+s\varepsilon_B+
		\frac{\hbar\Omega}{2},\qquad s=\pm1,
		\label{eq:magneto_quasienergies}
	\end{equation}
	and are defined modulo $\hbar\Omega$.
	
	The exact probability of a transition between the two instantaneous eigenbranches, for an initial eigenstate at $t=0$, is
	\begin{equation}
		P_{+\rightarrow-}^{(B)}(t)=
		\frac{\Delta_0^2(\hbar\Omega/2)^2}
		{D_0^2\varepsilon_B^2}
		\sin^2\left(\frac{\varepsilon_Bt}{\hbar}\right).
		\label{eq:magneto_nonadiabatic}
	\end{equation}
	For $\hbar\Omega\ll D_0$, the upper envelope is approximately $\Delta_0^2(\hbar\Omega/2)^2/D_0^4$. A sufficient adiabatic condition is therefore
	\begin{equation}
		\hbar\Omega\,\Delta_0\ll2D_0^2,
		\label{eq:magneto_adiabatic}
	\end{equation}
	which reduces to Eq.~\eqref{eq:adiabatic_condition} at $\Delta_B=0$.
	
	\subsection{Magnetic-field-dependent optical sidebands}
	
	To leading order in the static bias and magnetic field, we retain the unperturbed dipole matrix elements $d_-$ and $d_+$ from Eqs.~\eqref{eq:d_minus} and~\eqref{eq:d_plus}; corrections due to the dressing of the ground and excited states are controlled by the external-state admixture. The Fourier amplitudes have the same structure as in Eq.~\eqref{eq:floquet_fourier_components}, but with the mixing angle $\vartheta$ replaced by $\vartheta_B$. The four weights are
	\begin{align}
		W_{+,-1}^{(B)}&=\cos^2(\vartheta_B/2)|d_-|^2,&
		W_{+,0}^{(B)}&=\sin^2(\vartheta_B/2)|d_+|^2,\nonumber\\
		W_{-,-1}^{(B)}&=\sin^2(\vartheta_B/2)|d_-|^2,&
		W_{-,0}^{(B)}&=\cos^2(\vartheta_B/2)|d_+|^2.
		\label{eq:magneto_optical_weights}
	\end{align}
	They obey the same oscillator-strength sum rule as Eq.~\eqref{eq:optical_weight_sum}. The optical resonance frequencies become
	\begin{align}
		\omega_{s,-1}^{(B)}&=
		\frac{E_\perp-E_g+s\varepsilon_B}{\hbar}-\frac{\Omega}{2},\nonumber\\
		\omega_{s,0}^{(B)}&=
		\frac{E_\perp-E_g+s\varepsilon_B}{\hbar}+\frac{\Omega}{2}.
		\label{eq:magneto_optical_lines}
	\end{align}
	Thus, at fixed acoustic amplitude and frequency, tuning $B_z$ changes both the quasienergy splitting and the relative sideband weights. The corresponding absorptive response is obtained from Eq.~\eqref{eq:chi_imaginary} by replacing $W_{s,k}$ and $\omega_{s,k}$ with their magnetic-field-dependent counterparts.
	
	\subsection{Tunable geometric phase and topological readout}
	
	The same circular path has the instantaneous half-gap $D_0$ and accumulates the geometric phase in Eq.~\eqref{eq:weyl_berry_phase}. We operate the phase-sensitive protocol in the adiabatic regime defined by Eq.~\eqref{eq:magneto_adiabatic}; the exact transition amplitude in Eq.~\eqref{eq:magneto_nonadiabatic} quantifies the leading departure from this regime. The Berry phase is
	\begin{equation}
		\gamma_s(B_z)=s\pi\left(1-
		\frac{\Delta_B}{\sqrt{\Delta_0^2+\Delta_B^2}}\right)
		\quad (\mathrm{mod}\ 2\pi).
		\label{eq:magneto_gamma}
	\end{equation}
	A reference arm held at the same $A$ and $B_z$ has the same instantaneous eigenenergy, so the dynamical phases cancel in the ideal comparison. The resulting fringe displacement directly measures the latitude-loop Berry phase. Section~\ref{sec:interferometry} develops the corresponding interferometric signal and the reconstruction of the Chern number from a family of control loops.
	
\begin{figure*}[!t]
		\centering
		\includegraphics[width=0.88\textwidth]{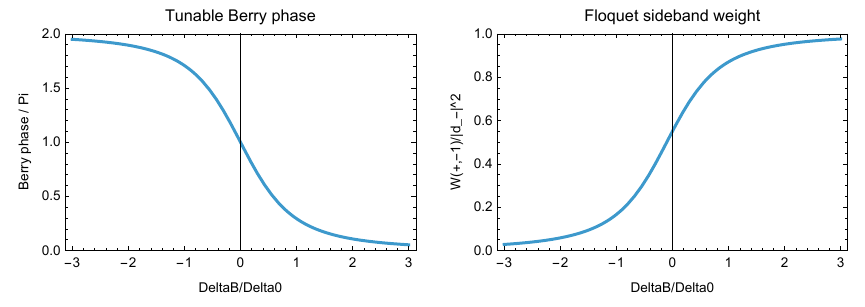}
		\caption{Magneto-acoustic readout at fixed acoustic coupling $\Delta_0$. The left panel plots the upper-branch Berry phase $\gamma_+/\pi=1-b/\sqrt{1+b^2}$ against $b=\Delta_B/\Delta_0$. The right panel plots the normalized Floquet sideband weight $W_{+,-1}^{(B)}/|d_-|^2=\tfrac12[1+(b+r)/\sqrt{1+(b+r)^2}]$, with $r=\hbar\Omega/(2\Delta_0)=0.10$. Both panels display dimensionless predictions of the effective magneto-Floquet model.}
		\label{fig:magneto_floquet_readout}
	\end{figure*}

	Figure~\ref{fig:magneto_floquet_readout} combines the magnetic-field dependence of the geometric phase with the corresponding variation of a representative Floquet sideband weight.

	\section{Material mapping and open-system decoherence}
	\label{sec:material_open_system}
	
	The projected Weyl Hamiltonian specifies the electronic response once the mechanical boundary coordinates and orbital field are known. This section connects those coordinates to the displacement, strain, and piezoelectric fields of a semiconductor quantum dot and derives the corresponding open-system structure. The mapping separates geometric interface motion from direct strain-induced band-edge modulation, while the Floquet-Markov treatment expresses relaxation and dephasing in terms of bath spectra and driven-state matrix elements \cite{WeissKrenner2018,Zhao2020,Climente2006,GrifoniHanggi1998}.
	
	\subsection{Effective-mass and electromechanical mapping}
	
	For a conduction-band electron in a III--V heterostructure, the single-band effective-mass description replaces $m$ by the conduction-band mass $m^*$. The characteristic confinement energy and boundary-coupling scale become
	\begin{equation}
		E_{n1}^*=\frac{\hbar^2\beta_{n1}^2}{2m^*R_0^2},
		\qquad
		g^*=\frac45 E_{n1}^*,
		\qquad
		\kappa_B^*=\frac{q\hbar}{2m^*}.
		\label{eq:material_effective_mass}
	\end{equation}
	The axial-bias separation is correspondingly $\Delta_{\rm sep}^*=(6/5)E_{n1}^*|\lambda_0|$. For an approximately isotropic conduction-band valley, a scalar $m^*$ is sufficient; anisotropic valleys and composition-dependent heterostructures require the appropriate mass tensor or position-dependent effective-mass operator. In a fixed spin-projection sector and in the absence of appreciable spin--orbit mixing, the spin-Zeeman energy is common to the two orbital states and shifts the doublet without changing its synthetic Weyl geometry. Spin--orbit coupling and band mixing can be included as additional projected terms when the target heterostructure requires them.
	
	Let $\mathbf U_{\rm el}(\mathbf r,t)$ be the elastic displacement field and
	\begin{equation}
		\epsilon_{ij}(\mathbf r,t)=\frac12\left(\partial_i U_{{\rm el},j}+\partial_j U_{{\rm el},i}\right)
		\label{eq:material_strain_tensor}
	\end{equation}
	its strain tensor. The normal displacement at the reference interface is $U_n(\Omega,t)=\hat{\mathbf r}\cdot\mathbf U_{\rm el}(R_0,\Omega,t)$. We define the dimensionless boundary coordinates by projecting this displacement onto the three angular profiles $f_j$ ($j=0,1,2$):
	\begin{align}
		G_{jk}&=\int d\Omega\,f_j(\Omega)f_k(\Omega),\nonumber\\
		\lambda_j(t)&=\frac{1}{R_0}\sum_{k=0}^2(G^{-1})_{jk}
		\int d\Omega\,f_k(\Omega)U_n(\Omega,t).
		\label{eq:material_boundary_projection}
	\end{align}
	For the orthogonal profiles used in this work,
	\begin{equation}
		G_{jk}=\begin{pmatrix}
			\frac{4\pi}{5}&0&0\\
			0&\frac{16\pi}{15}&0\\
			0&0&\frac{16\pi}{15}
		\end{pmatrix}.
		\label{eq:material_gram_matrix}
	\end{equation}
	This definition makes $\lambda_0$ the static axial-shape bias and $\lambda_{1,2}(t)$ the two driven quadrupolar coordinates. The elastic mode calculation supplies $U_n$ and therefore the transfer coefficients between the applied surface-acoustic-wave amplitudes and the effective boundary coordinates. In particular, $\lambda_j$ is a geometric interface coordinate; it is not identified directly with a strain component.
	
	A conduction-band electron also experiences a direct strain-induced potential. To leading order in the single-band description of a zincblende III--V conduction band, the band-edge shift is hydrostatic, $a_c\operatorname{Tr}\epsilon$, while the piezoelectric polarization produces an electrostatic potential. In the crystal frame, the leading zincblende piezoelectric polarization can be written as $\mathbf P_{\rm pz}=2e_{14}(\epsilon_{yz},\epsilon_{zx},\epsilon_{xy})$, and the potential follows from the corresponding electrostatic boundary-value problem \cite{BirPikus1974,Zhao2020}. For a dot whose crystallographic axes are rotated relative to the device axes, the strain tensor is first transformed into the crystal frame before this constitutive relation is applied. The electronic Hamiltonian therefore contains
	\begin{equation}
		H_{\rm mat}(\mathbf r,t)=a_c\operatorname{Tr}\epsilon(\mathbf r,t)+q\phi_{\rm pz}(\mathbf r,t),
		\label{eq:material_potential}
	\end{equation}
	in addition to the moving-interface confinement and the orbital minimal coupling. Its projection onto the unperturbed doublet is
	\begin{align}
		(V_{\rm mat})_{mm'}(t)
		&=\int_{r<R_0}d^3r\,
		\psi_{n1m}^*(\mathbf r)H_{\rm mat}(\mathbf r,t)
		\psi_{n1m'}(\mathbf r),\nonumber\\
		&\qquad m,m'=\pm1.
		\label{eq:material_projected_potential}
	\end{align}
	Decomposing this Hermitian matrix as $V_{\rm mat}=v_0I_2+\delta\mathbf d_{\rm mat}\cdot\boldsymbol\sigma$ separates a common energy shift from the material-induced displacement of the effective Weyl vector. A spatially uniform hydrostatic shift contributes only to $v_0$; spatially varying strain and piezoelectric fields can also generate traceless components. A slowly varying material correction therefore shifts and distorts the Weyl point. Within the projected doublet, its enclosed Chern number remains unchanged whenever the gap stays open on the chosen control surface. A sufficient condition on the unperturbed surface $D=D_*$ is $\max_{\mathcal S_{D_*}}|\delta\mathbf d_{\rm mat}|<D_*$. The full confined-state Chern number is preserved when, in addition, the material-induced coupling to external manifolds remains perturbative and the doublet stays separated from all other levels on the surface. For a finite-barrier heterostructure, $R_0$ denotes the characteristic confinement/interface scale and the hard-wall envelope functions are replaced by numerical finite-barrier envelopes; the same projected-matrix construction then evaluates the material correction without identifying the physical interface with an ideal Dirichlet wall.
	
	\begin{table}[!t]
		\caption{Material-level inputs and their roles in the projected confined-electron model. The entries define the mapping required for a device-specific evaluation.}
		\label{tab:material_mapping}
		\begin{ruledtabular}
			\begin{tabular}{p{0.31\columnwidth}p{0.58\columnwidth}}
				Model quantity & Semiconductor-dot input and role \\
				\hline
				$m$, $E_{n1}$, $g$ & Conduction-band mass $m^*$ and the corresponding confinement scales in Eq.~\eqref{eq:material_effective_mass} \\
				$R_0$ & Effective radius of the electron confinement region and its interface profile \\
				$\lambda_0,\lambda_1,\lambda_2$ & Angular projections of the normal interface displacement, Eq.~\eqref{eq:material_boundary_projection} \\
				$\epsilon_{ij}$, $\phi_{\rm pz}$ & Elastodynamic strain and piezoelectric potential entering the projected material correction \\
				$\Omega$, $U_n$ & Surface-acoustic-wave frequency and the normal-displacement mode profile \\
				$G_\mu(\omega)$ & Phonon and electrical-noise spectral densities determining relaxation and dephasing \\
				$T_{2,\rm int}^{\rm bath}$ & Bath-limited coherence time of the two interferometer arms \\
			\end{tabular}
		\end{ruledtabular}
	\end{table}
	
	\subsection{Device-scale screening and implementation conditions}
	\label{subsec:device_screening}
	
	We next give an order-of-magnitude screening of the control scales using a representative InAs/GaAs conduction-electron parameter set. We take $m^*=0.05m_0$ and $R_0=10\,\mathrm{nm}$, with the effective mass understood as a dot-dependent single-band value rather than the bulk InAs band-edge mass \cite{CalifanoHarrison2002}. For $n=l=1$, $\beta_{11}=4.4934$, and the axial bias $\lambda_0=0.03$, Eqs.~\eqref{eq:material_effective_mass} and the Weyl-control definition give
	\begin{align}
		E_{11}^*&\simeq153.9\,\mathrm{meV}, &
		g^*&\simeq123.1\,\mathrm{meV},\nonumber\\
		\Delta_{\rm sep}^*&\simeq5.54\,\mathrm{meV}, &
		D_*&=0.1\Delta_{\rm sep}^*\simeq0.554\,\mathrm{meV}.
		\label{eq:device_energy_scales}
	\end{align}
	These values reproduce the dimensionless control surface used in Sec.~\ref{sec:weyl} and provide a common reference for the acoustic estimate.
	
	For a surface acoustic wave with in-plane wave number $k_{\rm SAW}=2\pi/\Lambda_{\rm SAW}$, the displacement is approximately affine over a dot when $k_{\rm SAW}R_0\ll1$:
	\begin{equation}
		U_i(\mathbf r,t)\simeq U_i(\mathbf 0,t)+\epsilon_{ij}(t)r_j.
		\label{eq:local_affine_saw}
	\end{equation}
	The first term translates the dot as a whole; the local boundary deformation is determined by the strain tensor. On a spherical reference interface,
	\begin{equation}
		\frac{U_n(\hat{\mathbf r},t)}{R_0}
		\simeq \hat r_i\epsilon_{ij}(t)\hat r_j.
		\label{eq:normal_affine_strain}
	\end{equation}
	In crystal-aligned coordinates, the coefficients of the two in-plane quadrupoles are therefore
	\begin{equation}
		\lambda_1^{\rm SAW}\simeq\frac{\epsilon_{xx}-\epsilon_{yy}}{2},
		\qquad \lambda_2^{\rm SAW}\simeq\epsilon_{xy}.
		\label{eq:saw_quadrupole_projection}
	\end{equation}
	The same affine expansion also produces an axial component
	\begin{equation}
		\delta\lambda_0^{\rm SAW}(t)\simeq
		\frac{2}{3}\left[\epsilon_{zz}(t)-
		\frac{\epsilon_{xx}(t)+\epsilon_{yy}(t)}{2}\right].
		\label{eq:saw_axial_projection}
	\end{equation}
	We write the axial coordinate as $\lambda_0(t)=\bar\lambda_0+\delta\lambda_0^{\rm SAW}(t)$, where $\bar\lambda_0$ is the static isolation bias used to define the Weyl doublet. The present circular-drive model assumes that the residual acoustic modulation of this axial coordinate is small enough that the doublet--singlet gap remains open throughout the cycle. Within the selected $m=\pm1$ subspace, the axial component is proportional to the identity and therefore does not change the instantaneous two-level eigenvectors to first order; it does, however, modulate the separation from $m=0$ and must be retained when assessing leakage in a device-specific calculation.
	The out-of-plane shear components of a Rayleigh mode generate additional $l=2$, $m=\pm1$ angular profiles. In the ordered basis $\{|1,-1\rangle,|1,0\rangle,|1,+1\rangle\}$, define $f_{xz}=2\sin\theta\cos\theta\cos\phi$ and $f_{yz}=2\sin\theta\cos\theta\sin\phi$. Their angular matrices are
	\begin{align}
		A^{(xz)}&=\frac{\sqrt2}{5}
		\begin{pmatrix}
			0&1&0\\
			1&0&-1\\
			0&-1&0
		\end{pmatrix},\nonumber\\
		A^{(yz)}&=\frac{\sqrt2}{5}
		\begin{pmatrix}
			0&i&0\\
			-i&0&-i\\
			0&i&0
		\end{pmatrix}.
		\label{eq:saw_shear_angular_matrices}
	\end{align}
	The corresponding first-order boundary perturbation is $-2E_{11}^*(\epsilon_{xz}A^{(xz)}+\epsilon_{yz}A^{(yz)})$. It couples the selected $m=\pm1$ pair to $m=0$ with matrix-element magnitudes of order $g^*|\epsilon_{xz}\pm i\epsilon_{yz}|/\sqrt2$. These terms are off-resonant when the axial isolation gap is large, but they are absent from the ideal two-control Hamiltonian and must be included in the full strain-tensor projection. This is particularly relevant for the Metcalfe-type Rayleigh geometry, whose calculated strain field contains a nonzero $\epsilon_{xz}$ component in addition to $\epsilon_{xx}$ and $\epsilon_{zz}$ \cite{Metcalfe2010}.
	
	For a dominant in-plane longitudinal strain $\epsilon_\parallel$ propagating at azimuth $\vartheta$ relative to the $x$ axis, this reduces to
	\begin{equation}
		\begin{pmatrix}\lambda_1^{\rm SAW}\\\lambda_2^{\rm SAW}\end{pmatrix}
		\simeq\frac{\epsilon_\parallel}{2}
		\begin{pmatrix}\cos2\vartheta\\\sin2\vartheta\end{pmatrix}.
		\label{eq:saw_direction_map}
	\end{equation}
	Thus, two phase-locked SAW modes span the required quadrupolar control plane whenever their two projected strain vectors are linearly independent. For the illustrative directions $\vartheta_1=22.5^\circ$ and $\vartheta_2=67.5^\circ$, the normalized control matrix is
	\begin{equation}
		\begin{aligned}
			\mathsf M&=\frac12
			\begin{pmatrix}
				\cos 2\vartheta_1 & \cos 2\vartheta_2\\
				\sin 2\vartheta_1 & \sin 2\vartheta_2
			\end{pmatrix}\\
			&=\frac{1}{2\sqrt2}
			\begin{pmatrix}
				1&-1\\
				1&1
			\end{pmatrix},\\
			\det\mathsf M&=\frac14,\qquad
			\mathsf M^{\mathsf T}\mathsf M=\frac14 I_2.
		\end{aligned}
		\label{eq:saw_two_mode_matrix}
	\end{equation}
	Its columns are orthogonal and have equal norm, so this idealized pair gives a well-conditioned rank-two control map with condition number unity. Equal-amplitude drives in temporal quadrature are mapped to a circular trajectory in the $(\lambda_1,\lambda_2)$ plane, up to an overall rotation and scale. The actual propagation directions and drive amplitudes must be selected from anisotropic piezoelectric Rayleigh-mode solutions for the chosen wafer and transducer layout. Out-of-plane shear components such as $\epsilon_{xz}$ and $\epsilon_{yz}$ generate additional quadrupolar harmonics that couple the selected $p$-like doublet to the $m=0$ state. Their projected matrix elements are of order $g^*|\epsilon_{xz,yz}|$ and can be assessed directly once the full strain tensor at the dot is available. The affine mapping above is a kinematic inclusion-level estimate: elastic-contrast effects at the InAs/GaAs interface must be included in a device-specific calculation of the displacement field inside and around the dot.
	
	A useful experimental reference is the InAs/GaAs SAW experiment of Metcalfe \textit{et al.}, which operated at $\nu_{\rm SAW}=1.05\,\mathrm{GHz}$ with wavelength $\Lambda_{\rm SAW}=2.9\,\mu\mathrm m$ and reported calibrated vertical displacements at the dot of approximately $1.2$--$2.0\,\mathrm{pm}$ \cite{Metcalfe2010}. The corresponding wave number is $k_{\rm SAW}=2.17\times10^6\,\mathrm{m}^{-1}$. For a Rayleigh-mode polarization factor $\zeta_R=|u_\parallel^{\rm QD}/u_z^{\rm QD}|$ of order unity, the characteristic in-plane strain scale is $\epsilon_\parallel\sim\zeta_R k_{\rm SAW}|u_z^{\rm QD}|$. Using the in-plane projection in Eq.~\eqref{eq:saw_direction_map}, a representative quadrupolar amplitude is
	\begin{equation}
		\lambda_{\rm quad}^{\rm SAW}\sim\frac12 k_{\rm SAW}\zeta_R|u_z^{\rm QD}|
		\simeq\zeta_R(1.3\text{--}2.2)\times10^{-6}.
		\label{eq:saw_lambda_estimate}
	\end{equation}
	The numerical prefactor in Eq.~\eqref{eq:saw_lambda_estimate} is a plane-wave screening estimate; the quoted numerical range takes $\zeta_R=1$. The device value is fixed by the anisotropic strain tensor, including its depth dependence and polarization, together with the elastic displacement transfer across the InAs/GaAs interface, rather than by the vertical displacement alone. The resulting geometric coupling scale is
	\begin{equation}
		\Delta_0^{\rm SAW}=g^*\lambda_{\rm quad}^{\rm SAW}
		\sim0.16\text{--}0.27\,\mu\mathrm{eV}.
		\label{eq:saw_gap_estimate}
	\end{equation}
	At $1.05\,\mathrm{GHz}$, $\hbar\Omega=h\nu_{\rm SAW}\simeq4.34\,\mu\mathrm{eV}$, giving $x=\hbar\Omega/(2\Delta_0^{\rm SAW})\simeq8.1$--$13.6$. The exact rotating-frame result, Eq.~\eqref{eq:nonadiabatic_probability}, then gives $P_{\rm max}=x^2/(1+x^2)\simeq0.985\text{--}0.995$. Consequently, the demonstrated SAW operating point establishes strong acoustic modulation of optical transitions and provides a measured mechanical reference for the present screening. The orbital-control requirement is more specific: $\Delta_0$ is the off-diagonal coupling within the excited $p$-like doublet, whereas the optical-transition modulation measured in Ref.~\cite{Metcalfe2010} is primarily a diagonal shift of an interband excitonic line.
	
	For a quantitative target, requiring $P_{\rm max}\leq1\%$ gives $x\leq\sqrt{0.01/0.99}=0.1005$. At $1.05\,\mathrm{GHz}$ this requires
	\begin{equation}
		\Delta_0\gtrsim21.6\,\mu\mathrm{eV},\qquad
		\lambda_{\rm quad}\gtrsim1.76\times10^{-4}.
		\label{eq:saw_adiabatic_target}
	\end{equation}
	Under the same plane-wave displacement-to-strain scaling, the corresponding vertical displacement at the dot is approximately $160/\zeta_R\,\mathrm{pm}$, about $80/\zeta_R$ times the upper $2\,\mathrm{pm}$ value in the cited experiment. For $\zeta_R=1$, the linear-regime RF-power increase at fixed frequency and for the same transducer geometry is roughly $6.6\times10^3$ (about $38\,\mathrm{dB}$), before accounting for transducer, cavity, and interface-transfer efficiencies. For a nondispersive propagating SAW, simply lowering the frequency while holding the local displacement fixed does not improve the adiabaticity parameter: since $k_{\rm SAW}=2\pi\nu_{\rm SAW}/v_{\rm SAW}$ and $\lambda_{\rm quad}\simeq\pi\zeta_R\nu_{\rm SAW}u_z/v_{\rm SAW}$, one obtains
	\begin{equation}
		x=\frac{h\nu_{\rm SAW}}{2g^*\lambda_{\rm quad}}
		=\frac{\hbar v_{\rm SAW}}{g^*\zeta_R u_z},
		\label{eq:saw_frequency_invariant_adiabaticity}
	\end{equation}
	which is independent of frequency at fixed $u_z$, $v_{\rm SAW}$, and polarization factor. Thus, the frequency choice can be used to optimize coherence and measurement bandwidth after the required local strain has been reached. The primary design target is enhanced local strain per unit displacement, through increased displacement, strain-concentrating resonators or phononic structures, or a mode with a suitably enhanced spatial gradient. These conditions define a quantitative route for testing adiabatic orbital control alongside the interband optical modulation demonstrated in the cited SAW experiment.
	
	A second platform constraint is the intrinsic splitting of the electron $p$ shell. Atomistic pseudopotential calculations for self-assembled InAs/GaAs lens-shaped dots report electron $p$-level splittings of approximately $1$--$4\,\mathrm{meV}$, arising from the actual atomistic symmetry even when the continuum envelope shape is nominally cylindrical \cite{HeZunger2006}. In the projected doublet this splitting is a static transverse pseudofield of magnitude $|\mathbf d_{\rm ani}|\simeq\delta_p/2$. At zero orbital field, time-reversal symmetry constrains this orbital anisotropy to the transverse pseudospin plane; it therefore shifts the node in the $(\lambda_1,\lambda_2)$ plane and can be compensated by calibrated static quadrupolar biases. Relative to the illustrative control radius $D_*=0.554\,\mathrm{meV}$, the associated Weyl-node displacement is $|\mathbf d_{\rm ani}|/D_*\simeq0.9\text{--}3.6$. The lower end is marginal, while much of the reported range places the uncorrected node outside the control surface used here. A device implementation therefore requires a sufficiently symmetric dot or a calibrated static quadrupolar compensation that brings the shifted node into the accessible control region. In the present effective model, the corresponding compensation scale is $\lambda_{\rm comp}=|\mathbf d_{\rm ani}|/g^*\simeq0.0041$--$0.0163$, to be compared with the illustrative dynamical radius $\rho_{\max}=0.0045$. Thus, even the lower end calls for accurate static calibration, while much of the reported splitting range requires a larger static compensation than the available illustrative AC excursion. Such compensation shifts the node but preserves its unit Chern charge whenever the doublet remains isolated and the control surface stays gapped. The external-state admixture values reported above refer to the unshifted illustrative control surface; after applying a device-specific static compensation, the admixture scan must be repeated about the compensated node.
	
	This screening identifies the two principal conditions for a material realization: a pair of independently phased acoustic modes whose projected strain vectors span the $(\lambda_1,\lambda_2)$ plane, and sufficient acoustic coupling together with static compensation of the intrinsic orbital anisotropy. A quantitative prediction for a particular InAs/GaAs device additionally requires an anisotropic piezoelectric-elastic calculation of the SAW modes, finite-barrier or atomistic electronic wave functions for the actual dot geometry, and the corresponding projected deformation-potential and piezoelectric matrix elements. The phonon-limited $T_1$ and $T_2$ must then be evaluated from those same mode profiles and electronic form factors. The present estimates therefore provide a reproducible device-scale feasibility screen and specify the inputs for a full heterostructure calculation.
	
	\subsection{Floquet-Markov dynamics of the driven doublet}
	
	The orbital doublet couples to acoustic phonons and electrical fluctuations through operators obtained by projecting the deformation-potential and piezoelectric interactions onto the confined states. We write the system--bath interaction in the general form
	\begin{equation}
		H_{\rm SB}=\sum_\mu S_\mu\otimes B_\mu,
		\label{eq:system_bath_coupling}
	\end{equation}
	where the dimensionless system operators $S_\mu$ contain the electronic form factors and $B_\mu$ are bath operators with dimensions of energy. Their equilibrium correlation spectra are
	\begin{equation}
		G_\mu(\omega)=\int_{-\infty}^{\infty}dt\,e^{i\omega t}
		\langle B_\mu(t)B_\mu(0)\rangle_{\rm bath}.
		\label{eq:bath_spectral_density}
	\end{equation}
	For the periodically driven Hamiltonian, let $\epsilon_s\equiv\mu_s^{(B)}$ denote the quasienergy in the periodic-mode convention of Eq.~\eqref{eq:magneto_quasienergies}, and write
	\begin{equation}
		|\psi_s(t)\rangle=e^{-i\epsilon_st/\hbar}|u_s(t)\rangle,
		\qquad |u_s(t+T)\rangle=|u_s(t)\rangle,
		\label{eq:floquet_states_open}
	\end{equation}
	be the Floquet solutions, with $T=2\pi/\Omega$. We define the Fourier components of the system coupling in the Floquet basis by
	\begin{equation}
		S_{\mu,s's}^{(n)}=\frac1T\int_0^Tdt\,e^{in\Omega t}
		\langle u_{s'}(t)|S_\mu|u_s(t)\rangle,
		\label{eq:floquet_bath_matrix_elements}
	\end{equation}
	so that the periodic matrix element is expanded with factors $e^{-in\Omega t}$. The bath is sampled at the sideband-resolved transition frequencies
	\begin{equation}
		\omega_{ss'}^{(n)}=\frac{\epsilon_s-\epsilon_{s'}}{\hbar}+n\Omega,
	\end{equation}
	and, for independent bath channels, the corresponding weak-coupling rates are
	\begin{align}
		\Gamma_{s\rightarrow s'}^{(n)}
		&=\frac1{\hbar^2}\sum_\mu
		|S_{\mu,s's}^{(n)}|^2
		G_\mu\!\left(\omega_{ss'}^{(n)}\right),\nonumber\\
		\Gamma_{s\rightarrow s'}&=\sum_n\Gamma_{s\rightarrow s'}^{(n)}.
		\label{eq:floquet_transition_rates}
	\end{align}
	These expressions are the Floquet version of the Golden-rule transition rates: the drive opens channels separated by integer multiples of $\Omega$, and each channel probes the bath spectrum at its own transition frequency \cite{GrifoniHanggi1998}. Under weak system--bath coupling, a short bath-memory time, and a secular approximation that resolves the relevant Floquet transitions, the density matrix in the Floquet basis obeys
	\begin{align}
		\dot{\widetilde\rho}={}&-\frac{i}{\hbar}[H_F+H_{\rm LS},\widetilde\rho]
		+\sum_{s\ne s'}\Gamma_{s\rightarrow s'}
		\mathcal D[|v_{s'}\rangle\langle v_s|]\widetilde\rho
		\nonumber\\
		&+\frac{\Gamma_\phi^{F}}2\mathcal D[\tau_z]\widetilde\rho.
		\label{eq:floquet_markov_master}
	\end{align}
	where $H_F=\sum_s\epsilon_s|v_s\rangle\langle v_s|$ is the Floquet generator in the chosen quasienergy zone, $H_{\rm LS}$ is the bath-induced Lamb shift, $|v_s\rangle$ are the corresponding Floquet-basis states in the rotating frame, and $\tau_z=|v_+\rangle\langle v_+|-|v_-\rangle\langle v_-|$. The dissipator is $\mathcal D[L]\rho=L\rho L^\dagger-\tfrac12\{L^\dagger L,\rho\}$. The diagonal Fourier matrix elements $S_{\mu,ss}^{(n)}$ determine the pure-dephasing coefficient $\Gamma_\phi^F$ through the zero- and drive-harmonic bath spectra. Near unresolved quasienergy crossings or when the secular approximation is not controlled, the corresponding nonsecular Floquet-Redfield equation is required.
	
	The total downward and upward rates are $\Gamma_\downarrow=\sum_n\Gamma_{+\rightarrow-}^{(n)}$ and $\Gamma_\uparrow=\sum_n\Gamma_{-\rightarrow+}^{(n)}$, respectively. In the static limit, detailed balance gives $\Gamma_\uparrow/\Gamma_\downarrow=\exp[-2D_0/(k_BT_{\rm bath})]$. Under periodic driving, the individual sidebands exchange integer drive quanta with the system, so the total upward and downward rates are determined by the sideband-resolved bath spectra and do not in general obey a single Gibbs ratio. Defining $\Gamma_1=\Gamma_\downarrow+\Gamma_\uparrow$, the orbital relaxation and coherence times in the secular two-level description are
	\begin{equation}
		T_{1,\rm orb}^{-1}=\Gamma_1,
		\qquad
		T_{2,\rm orb}^{-1}=\frac{\Gamma_1}{2}+\Gamma_\phi^{F}.
		\label{eq:orbital_T1_T2}
	\end{equation}
	The bath spectrum and the Floquet matrix elements in Eqs.~\eqref{eq:bath_spectral_density}--\eqref{eq:floquet_transition_rates} provide a direct route to evaluating these rates for a specified dot and acoustic environment \cite{Climente2006}.
	
	The orbital coherence time $T_{2,\rm orb}$ characterizes superpositions within the confined doublet. The interferometer stores coherence between its two path labels, so its bath-limited path-coherence time is denoted by $T_{2,\rm int}^{\rm bath}$. The two times are independent effective parameters unless the coupling of the environment to the internal orbital state and to the interferometer arms is specified. Here $T_{2,\rm int}^{\rm bath}$ is the path-coherence time obtained after the relevant bath channels have been projected onto the two-arm degree of freedom.
	
	\subsection{Quasistatic control noise and interferometric visibility}
	
	Slow fluctuations of the magnetic bias and acoustic coupling are treated as quasistatic during an individual control cycle. They are statistically distinct from the short-memory bath channels that determine the Floquet--Markov rates. We write the instantaneous control parameters as
	\begin{equation}
		\Delta_B^{\rm tot}=\Delta_B+\delta\Delta_B,
		\qquad
		\Delta_0^{\rm tot}=\Delta_0+\delta\Delta_0,
		\label{eq:quasistatic_control_fluctuations}
	\end{equation}
	where $\Delta_B$ and $\Delta_0$ denote the mean operating values. The zero-mean fluctuations are taken to be jointly Gaussian, with covariance matrix
	\begin{equation}
		\Sigma=\begin{pmatrix}
			\sigma_{\Delta_B}^2&C_{B\Delta}\\
			C_{B\Delta}&\sigma_{\Delta_0}^2
		\end{pmatrix},
		\qquad
		c=\frac{C_{B\Delta}}{\sigma_{\Delta_B}\sigma_{\Delta_0}}.
		\label{eq:control_noise_covariance}
	\end{equation}
	It is convenient to introduce the dimensionless bias and noise amplitudes
	\begin{equation}
		b=\frac{\Delta_B}{\Delta_0},
		\qquad
		r_B=\frac{\sigma_{\Delta_B}}{\Delta_0}
		=\frac{|\kappa_B|\sigma_B}{\Delta_0},
		\qquad
		r_\Delta=\frac{\sigma_{\Delta_0}}{\Delta_0}.
		\label{eq:dimensionless_control_noise}
	\end{equation}
	The nonsingular covariance model uses $-1<c<1$; the perfectly correlated limits $c=\pm1$ are obtained by continuity. In terms of normalized fluctuations $x=\delta\Delta_B/\Delta_0$ and $y=\delta\Delta_0/\Delta_0$, their joint probability density is
	\begin{equation}
		p_c(x,y)=\frac{e^{-Q_c(x,y)}}
		{2\pi r_Br_\Delta\sqrt{1-c^2}},
		\label{eq:normalized_noise_distribution}
	\end{equation}
	where the quadratic form in the exponent is
	\begin{equation}
		Q_c(x,y)=\frac{1}{2(1-c^2)}
		\left[\frac{x^2}{r_B^2}-\frac{2cxy}{r_Br_\Delta}
		+\frac{y^2}{r_\Delta^2}\right].
		\label{eq:noise_quadratic_form}
	\end{equation}
	
	For a given noise realization, the geometric phase is evaluated at the fluctuating controls. Defining
	\begin{equation}
		\gamma_s^{\rm geom}(b',a')=s\pi\left[
		1-\frac{b'}{\sqrt{b'^2+a'^2}}\right],
		\label{eq:normalized_geometric_phase}
	\end{equation}
	the ensemble-averaged phase factor is
	\begin{equation}
		\mathcal C_s(b;r_B,r_\Delta,c)
		=\int_{-\infty}^{\infty}dx\int_{-\infty}^{\infty}dy\,
		p_c(x,y)e^{i\gamma_s^{\rm geom}(b+x,1+y)}.
		\label{eq:exact_gaussian_coherence}
	\end{equation}
	This expression retains the nonlinear dependence of the geometric phase on both fluctuating controls. The effective phase of the averaged fringe and its visibility are
	\begin{equation}
		\gamma_s^{\rm eff}=\arg\mathcal C_s,
		\qquad
		\mathcal V(T,B_z,\Delta_0)
		=\mathcal V_{\rm bath}(T)|\mathcal C_s|,
		\label{eq:material_visibility_general}
	\end{equation}
	where
	\begin{equation}
		\mathcal V_{\rm bath}(T)=\mathcal V_0
		\exp\!\left(-\frac{T}{T_{2,\rm int}^{\rm bath}}\right)
		\label{eq:bath_limited_visibility}
	\end{equation}
	is the visibility limited by the bath-induced coherence of the two interferometer paths. For the two branches, the symmetric Gaussian average gives complex-conjugate coherence factors, so that the visibility is branch independent and the effective phases have opposite signs.
	
	The full Gaussian average in Eq.~\eqref{eq:exact_gaussian_coherence} is evaluated numerically in the parameter maps below. Its small-noise limit recovers the familiar cumulant expression. Defining $\boldsymbol\eta=(\Delta_B,\Delta_0)$ and evaluating derivatives at the mean operating point,
	\begin{align}
		\frac{\partial\gamma_s}{\partial\Delta_B}
		&=-s\pi\frac{\Delta_0^2}{D_0^3},\nonumber\\
		\frac{\partial\gamma_s}{\partial\Delta_0}
		&=s\pi\frac{\Delta_B\Delta_0}{D_0^3},
		\label{eq:material_phase_gradient}
	\end{align}
	the leading quasistatic dephasing exponent is
	\begin{equation}
		\begin{aligned}
			\chi_{\rm qs}
			&=\frac12(\nabla_{\boldsymbol\eta}\gamma_s)^T
			\Sigma(\nabla_{\boldsymbol\eta}\gamma_s)\\
			&=\frac{\pi^2}{2D_0^6}\Bigl[
			\sigma_{\Delta_B}^2\Delta_0^4
			-2C_{B\Delta}\Delta_B\Delta_0^3\\
			&\hspace{2.1em}
			+\sigma_{\Delta_0}^2\Delta_B^2\Delta_0^2
			\Bigr].
		\end{aligned}
		\label{eq:material_quasistatic_exponent}
	\end{equation}
	and $|\mathcal C_s|\simeq e^{-\chi_{\rm qs}}$. Magnetic-bias noise produces its strongest first-order phase broadening at the equator, $\Delta_B=0$, whereas acoustic-amplitude noise has zero first-order phase sensitivity there. The two noise channels therefore have distinct control-space signatures. The exact average also captures phase shifts and visibility changes beyond this linearized limit. The Gaussian amplitude model is a local description appropriate when $r_\Delta\ll1$, for which realizations with a sign-reversed effective drive amplitude have negligible weight. When fluctuations appreciably change the instantaneous gap or induce nonadiabatic transitions, the appropriate extension is an ensemble average of the full driven propagator.
	
	\subsection{Field-dependent visibility and interferometric quantum Fisher information}
	
	The quasistatic average makes both the contrast and the observed fringe phase functions of the control parameters. For the two-arm density matrix
	\begin{equation}
		\varrho_{\rm int}=\frac12\begin{pmatrix}
			1&\mathcal V e^{-i\gamma_s^{\rm eff}}\\
			\mathcal V e^{i\gamma_s^{\rm eff}}&1
		\end{pmatrix},
		\label{eq:material_interferometer_density}
	\end{equation}
	the quantum Fisher information for estimating $B_z$ at fixed mean $\Delta_0$ is
	\begin{equation}
		\mathcal F_{B_z}^{\rm int}
		=\mathcal V^2\left(\partial_{B_z}\gamma_s^{\rm eff}\right)^2
		+\frac{\left(\partial_{B_z}\mathcal V\right)^2}
		{1-\mathcal V^2}.
		\label{eq:material_interferometer_qfi}
	\end{equation}
	The first term is the information encoded in the averaged geometric phase, while the second is information carried by the field dependence of the fringe contrast. Both terms are operationally available when the noise covariance and bath-limited visibility are calibrated. If these quantities are unknown, they must be included as nuisance parameters in a joint estimation model. The derivatives of $\gamma_s^{\rm eff}$ and $\mathcal V$ follow directly from the Gaussian coherence factor in Eq.~\eqref{eq:exact_gaussian_coherence}; the phase-only expression is recovered as the noise amplitudes tend to zero.
	
\begin{figure*}[!t]
		\centering
		\includegraphics[width=0.96\textwidth]{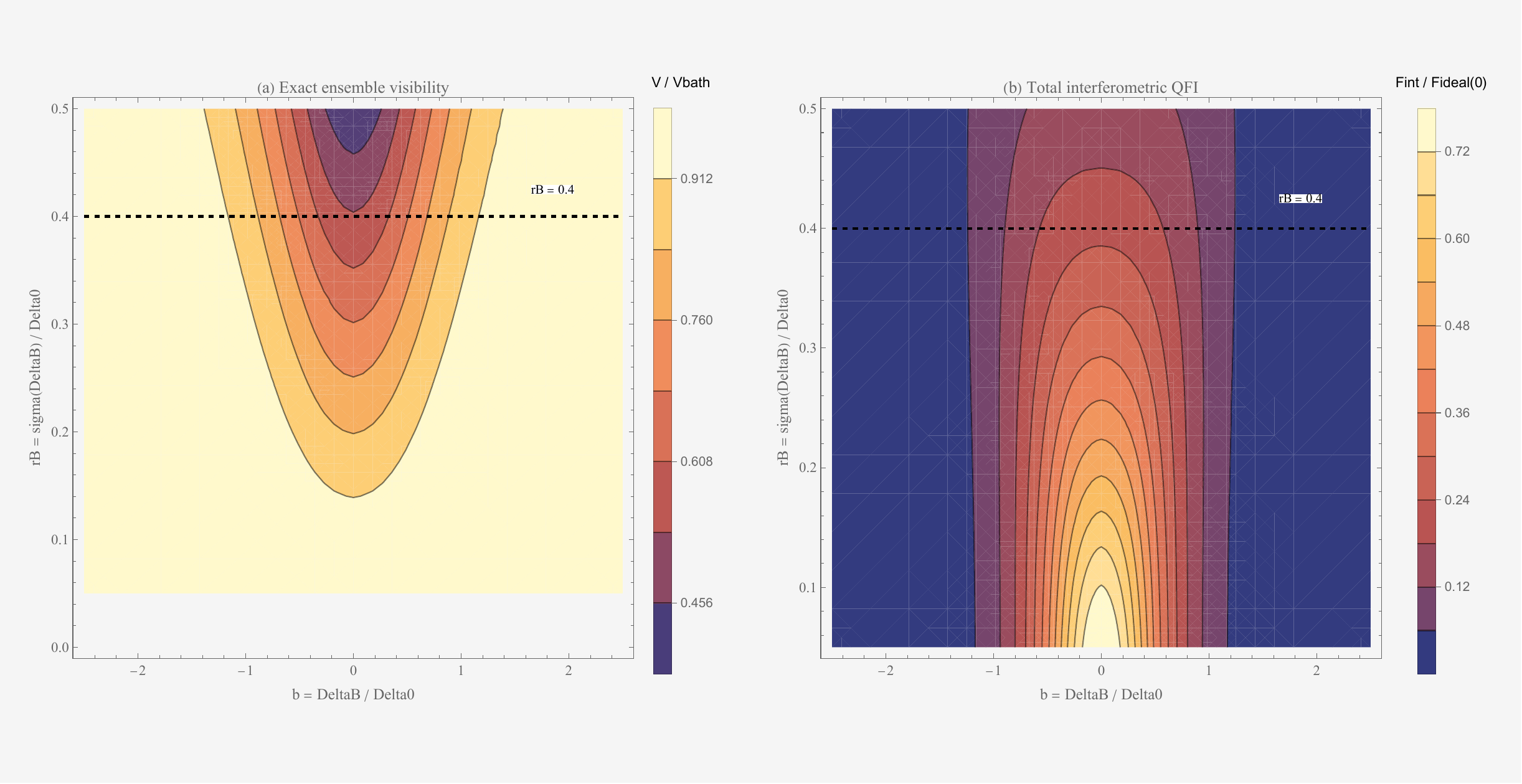}
		\caption{Exact Gaussian-noise effects on geometric-phase interferometry and quantum metrology. (a) Normalized visibility $\mathcal V/\mathcal V_{\rm bath}$ as a function of the normalized mean bias $b=\Delta_B/\Delta_0$ and the rms magnetic-energy noise $r_B=\sigma_{\Delta_B}/\Delta_0=|\kappa_B|\sigma_B/\Delta_0$. The acoustic-amplitude noise is fixed at $r_\Delta=0.08$, the correlation coefficient is $c=0$, and the bath-limited visibility is $\mathcal V_{\rm bath}=0.90$. (b) Total interferometric QFI, including both effective-phase and visibility-gradient contributions, normalized to the ideal zero-field value $\mathcal F_{b,\rm ideal}^{\rm int}(0)=\pi^2$ for the dimensionless parameter $b$. Both panels are obtained from the full Gaussian average of the phase factor using Gauss--Hermite quadrature. The dashed horizontal line marks $r_B=0.4$. The dimensionless noise amplitudes are illustrative and can be rescaled to a device-specific covariance matrix.}
		\label{fig:material_decoherence}
	\end{figure*}

	Figure~\ref{fig:material_decoherence} displays contour maps of the exact Gaussian-noise visibility and the corresponding interferometric QFI. The maps resolve the joint dependence on the mean orbital bias and magnetic-noise amplitude while keeping the acoustic-amplitude noise and noise correlation fixed. The dashed line marks $r_B=0.4$, the representative noise level used for comparison in the discussion.
	
	\section{A phase-sensitive interferometric protocol}
	\label{sec:interferometry}
	
	The optical spectrum resolves the Floquet quasienergies and transition weights. A phase-sensitive comparison between two coherent interferometer arms provides the complementary direct measurement of the geometric phase. In arm A, an eigenbranch is transported adiabatically around a closed loop in the control space. In arm B, the system is held at a reference point with the same instantaneous eigenenergy. For the circular paths considered here, the reference arm can be chosen at the same radius and at the same fixed orbital field, so the dynamical phases cancel in the ideal two-level comparison.
	
	In the noiseless limit, the loop $\lambda_1=\rho_0\cos\alpha$, $\lambda_2=\rho_0\sin\alpha$ gives the ideal Berry phase $\gamma_s=\pi$ modulo $2\pi$ at zero orbital field; finite field continuously tunes it according to Eq.~\eqref{eq:magneto_gamma}. With quasistatic control noise, the observed fringe phase is the ensemble-averaged phase $\gamma_s^{\rm eff}=\arg\mathcal C_s$ defined in Eq.~\eqref{eq:material_visibility_general}. After recombination with a controllable reference phase $\varphi$, the two output ports define a binary measurement. For a cycle duration $T$, define $\mathcal V=\mathcal V(T,B_z,\Delta_0)$ and $\psi=\varphi+\gamma_s^{\rm eff}(B_z,\Delta_0)$. The probability at the first port and its output signal are
	\begin{align}
		P_1(\varphi,T;B_z,\Delta_0)&=\frac12[1+\mathcal V\cos\psi],
		\label{eq:interferometer_probability}\\
		I(\varphi,T;B_z,\Delta_0)&=I_{\rm av}[1+\mathcal V\cos\psi].
		\label{eq:interferometer_signal}
	\end{align}
	The visibility is determined by the bath-induced path coherence and quasistatic control noise in Sec.~\ref{sec:material_open_system}. In the absence of quasistatic noise, the model reduces to the exponential form $\mathcal V=\mathcal V_0e^{-T/T_{2,\rm int}^{\rm bath}}$.
	The visibility controls the fringe contrast, while the effective fringe phase tracks the geometric response after ensemble averaging over the quasistatic control fluctuations. In the zero-noise limit, this phase reduces to the ideal Berry phase.
	
	A family of latitude loops maps the Berry phase as a function of $\Delta_B$. Sampling these loops over a closed surface in the three-dimensional control space reconstructs the Berry flux and its Chern number. In parallel, the optical sideband intensities resolve the Floquet-state composition. The corresponding implementation sequence consists of coherent splitting, adiabatic transport, phase-stable recombination, and calibration of residual arm-dependent dynamical phases; these steps define a concrete roadmap for phase-sensitive topological readout.
	
	\begin{figure}[!htbp]
		\centering
		\includegraphics[width=\columnwidth]{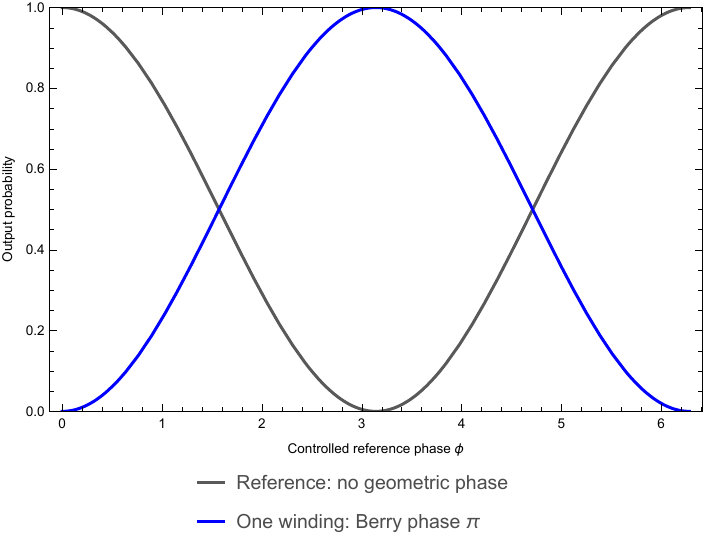}
		\caption{Interferometric output probability versus the controllable reference phase $\varphi$. At zero orbital field, the transported branch acquires $\gamma=\pi$ modulo $2\pi$, shifting the fringes by $\pi$. A finite orbital field continuously tunes the fringe displacement according to Eq.~\eqref{eq:magneto_gamma}.}
		\label{fig:interferometric_fringes}
	\end{figure}

	\section{Quantum metrology and Fisher-information bounds}
	\label{sec:quantum_metrology}
	
	The quantum metric derived in Secs.~\ref{sec:quantum_geometry} and~\ref{sec:weyl} has a direct operational meaning: for a pure, parameter-dependent eigenstate, it determines the quantum Fisher information and therefore the ultimate precision of local parameter estimation. This connection turns the geometric response of the confined doublet into quantitative bounds for estimating the deformation and magnetic controls \cite{Liu2020QFIM}. Throughout this section, the QFI is evaluated within the projected two-level model; the external-state admixture calculated in Sec.~\ref{sec:weyl} specifies the perturbative regime in which this description applies.
	
	For a normalized pure state $|u_s(\mathbf{x})\rangle$, with $s=\pm1$, the quantum Fisher-information matrix (QFIM) is four times the quantum metric,
	\begin{align}
		\mathcal F_{ij}^{(s)}(\mathbf{x})
		&=4\,\mathrm{Re}\!\left[
		\langle\partial_i u_s|\partial_j u_s\rangle
		-\langle\partial_i u_s|u_s\rangle
		\langle u_s|\partial_j u_s\rangle\right]\nonumber\\
		&=4g_{ij}^{(s)}(\mathbf{x}).
		\label{eq:qfim_def}
	\end{align}
	For $N$ independent preparations and measurements, the single-parameter quantum Cram\'er--Rao bound for a locally unbiased estimator of an identifiable parameter $\xi$ is
	\begin{equation}
		\mathrm{Var}(\hat\xi)\geq\frac{1}{N\mathcal F_{\xi\xi}}.
		\label{eq:qcrb_single_parameter}
	\end{equation}
	The QFIM in the present model has a radial null direction: rescaling the effective field changes the eigenenergies while leaving the instantaneous eigenvectors unchanged. We therefore formulate the precision bounds for one identifiable parameter at a time, with the remaining controls held fixed, and treat the null radial direction separately from the state-based estimation problem.
	
	\subsection{Planar deformation metrology}
	
	In the zero-field planar limit, the polar-coordinate quantum metric of Sec.~\ref{sec:quantum_geometry} gives
	\begin{equation}
		\mathcal F_{\rho\rho}^{(s)}=0,\qquad
		\mathcal F_{\alpha\alpha}^{(s)}=1,\qquad
		\mathcal F_{\rho\alpha}^{(s)}=0.
		\label{eq:qfi_planar_polar}
	\end{equation}
	Thus, the instantaneous eigenstate carries no information about the deformation magnitude $\rho$, whereas it retains a finite and radius-independent sensitivity to the quadrupolar orientation $\alpha$. The magnitude remains accessible through the energy splitting $2g\rho$. The local single-parameter bound for the orientation is
	\begin{equation}
		\delta\alpha\geq\frac{1}{\sqrt N}.
		\label{eq:qcrb_alpha}
	\end{equation}
	For a tangential displacement $\delta\lambda_\perp=\rho\,\delta\alpha$ in the $(\lambda_1,\lambda_2)$ plane, the corresponding Cartesian QFI eigenvalue is $\mathcal F_\perp=1/\rho^2$, and hence
	\begin{equation}
		\delta\lambda_\perp\geq\frac{\rho}{\sqrt N}.
		\label{eq:qcrb_lambda_perp}
	\end{equation}
	
	\subsection{Quantum Fisher information in the Weyl control space}
	
	Introduce the energy-valued coordinates
	\begin{equation}
		\mathbf u=(u_1,u_2,u_3)=(g\lambda_1,g\lambda_2,\Delta_B),\qquad
		D=|\mathbf u|.
		\label{eq:metrology_u_coordinates}
	\end{equation}
	The reflection in the second component of the Bloch vector, $\mathbf d=(u_1,-u_2,u_3)$, leaves the metric invariant. The QFIM in these coordinates is therefore
	\begin{equation}
		\mathcal F_{ab}^{(s)}
		=4g_{ab}^{(s)}
		=\frac{1}{D^2}\left(\delta_{ab}-\hat u_a\hat u_b\right),
		\qquad \hat{\mathbf u}=\frac{\mathbf u}{D}.
		\label{eq:qfi_weyl_cartesian}
	\end{equation}
	Using spherical coordinates
	\begin{equation}
		u_1=D\sin\theta\cos\alpha,\quad
		u_2=D\sin\theta\sin\alpha,\quad
		u_3=D\cos\theta,
		\label{eq:metrology_spherical_coords}
	\end{equation}
	where $\cos\theta=\Delta_B/D$ and $\sin\theta=g\rho/D$, the quantum line element and QFIM become
	\begin{align}
		ds_{\rm Q}^2&=\frac14(d\theta^2+\sin^2\theta\,d\alpha^2),\nonumber\\
		\mathcal F_{(D,\theta,\alpha)}^{(s)}
		&=\mathrm{diag}(0,1,\sin^2\theta).
		\label{eq:qfi_weyl_spherical}
	\end{align}
	For local estimation of either angular coordinate with the other held fixed, the corresponding bounds are
	\begin{equation}
		\delta\theta\geq\frac{1}{\sqrt N},\qquad
		\delta\alpha\geq\frac{1}{\sqrt N\sin\theta}
		=\frac{D}{\sqrt N\,g\rho}.
		\label{eq:qcrb_weyl_angles}
	\end{equation}
	The azimuthal coordinate becomes unidentifiable at the poles, where $\sin\theta=0$, as also indicated by the vanishing azimuthal QFI.
	
	The QFIM also exposes a genuine multiparameter feature of the Weyl geometry. With the coordinate orientation $(\theta,\alpha)$ used above, the Berry curvature is $F_{\theta\alpha}^{(s)}=s\sin\theta/2$, so that $\mathrm{Im}\,Q_{\theta\alpha}^{(s)}=-s\sin\theta/4$. For a pure-state multiparameter model, simultaneous attainability of the SLD bounds requires the relevant imaginary QGT components to vanish. Here $\mathrm{Im}\,Q_{\theta\alpha}^{(s)}\ne0$ throughout the open sphere, so the two angular SLD bounds cannot in general be saturated simultaneously. The individual bounds in Eq.~\eqref{eq:qcrb_weyl_angles} are therefore single-parameter limits; the ultimate joint-estimation cost is described by the Holevo Cram\'er--Rao bound \cite{Matsumoto2002,Liu2020QFIM}. The same relation between Berry curvature and trade-offs in multiparameter precision has been discussed in Ref.~\cite{Guo2016BerryCurvature}.
	
	\subsection{Orbital magnetometry}
	
	At fixed acoustic deformation, define $\Delta_0=g\rho$ and $D_0=\sqrt{\Delta_0^2+\Delta_B^2}$. Since
	\begin{equation}
		\Delta_B=\kappa_B B_z,\qquad \kappa_B=\frac{q\hbar}{2m},
		\label{eq:metrology_kappaB}
	\end{equation}
	and $\partial\theta/\partial\Delta_B=-\Delta_0/D_0^2$, the QFI for estimating the laboratory field from an instantaneous eigenstate is
	\begin{equation}
		\mathcal F_{B_z}^{\rm inst}
		=\kappa_B^2\frac{\Delta_0^2}{D_0^4}.
		\label{eq:qfi_bz_instantaneous}
	\end{equation}
	The corresponding single-parameter precision bound is
	\begin{equation}
		\delta B_z\geq\frac{1}{\sqrt{N\mathcal F_{B_z}^{\rm inst}}}
		=\frac{2m}{|q|\hbar}\frac{D_0^2}{\Delta_0\sqrt N}
		=\frac{2m}{|q|\hbar}\frac{D_0}{\sin\theta\sqrt N}.
		\label{eq:qcrb_bz_instantaneous}
	\end{equation}
	At fixed $\Delta_0$, the local magnetic sensitivity is maximal on the equatorial plane, $\Delta_B=0$ ($\theta=\pi/2$), where
	\begin{equation}
		\delta B_z\geq\frac{2m}{|q|\hbar}\frac{\Delta_0}{\sqrt N}.
		\label{eq:qcrb_bz_equator}
	\end{equation}
	Reducing $\Delta_0$ improves this pointwise bound while closing the instantaneous doublet gap at $B_z=0$. The associated adiabaticity condition then requires a slower cycle, and the longer interrogation time increases the coherence penalty. The operating point is also constrained by the external-state admixture, which sets the validity range of the projected doublet.
	
	\subsection{Fisher information of the interferometric readout}
	
	The interferometer of Sec.~\ref{sec:interferometry} encodes the magnetic field in the geometric phase accumulated over a complete control cycle. In the presence of quasistatic control fluctuations, both the visibility and the observed phase are determined by the averaged coherence factor of Sec.~\ref{sec:material_open_system}. We therefore write $\mathcal V=\mathcal V(T,B_z,\Delta_0)$ and $\gamma_s^{\rm eff}=\arg\mathcal C_s$, with $\Delta_0$ held fixed during field estimation. The corresponding two-arm output state is
	\begin{equation}
		\varrho_{\rm int}(B_z)=\frac12
		\begin{pmatrix}
			1&\mathcal V e^{-i\gamma_s^{\rm eff}}\\
			\mathcal V e^{i\gamma_s^{\rm eff}}&1
		\end{pmatrix}.
		\label{eq:interferometer_density_matrix}
	\end{equation}
	For a two-arm state with field-dependent visibility and phase, the QFI contains both contrast- and phase-estimation contributions,
	\begin{equation}
		\mathcal F_{B_z}^{\rm int}
		=\mathcal V^2\left(\partial_{B_z}\gamma_s^{\rm eff}\right)^2
		+\frac{(\partial_{B_z}\mathcal V)^2}{1-\mathcal V^2},
		\label{eq:qfi_interferometer_general}
	\end{equation}
	where the derivatives are evaluated at fixed $T$ and mean $\Delta_0$. The second term quantifies information carried by the field dependence of the fringe contrast. For the dimensionless bias $b=\Delta_B/\Delta_0$ at fixed $\Delta_0$, the corresponding QFI obeys $\mathcal F_{B_z}^{\rm int}=(\kappa_B/\Delta_0)^2\mathcal F_b^{\mathrm{int}}$.
	
	For reference, the noiseless geometric phase has derivative
	\begin{equation}
		\frac{\partial\gamma_s}{\partial B_z}
		=-s\pi\kappa_B\frac{\Delta_0^2}{D_0^3}.
		\label{eq:gamma_derivative_bz}
	\end{equation}
	With quasistatic noise, the derivative entering Eq.~\eqref{eq:qfi_interferometer_general} is instead $\partial_{B_z}\gamma_s^{\rm eff}=\partial_{B_z}\arg\mathcal C_s$, evaluated from the exact Gaussian average. Equation~\eqref{eq:gamma_derivative_bz} is recovered when $r_B,r_\Delta\rightarrow0$.
	
	For a binary measurement that records which output port receives each probe, define $\psi=\varphi+\gamma_s^{\rm eff}$ and use a prime to denote differentiation with respect to $B_z$ at fixed $T$ and mean $\Delta_0$. The classical Fisher information is
	\begin{align}
		F_{\rm cl}(B_z)
		&=\frac{1}{P_1(1-P_1)}
		\left(\frac{\partial P_1}{\partial B_z}\right)^2\nonumber\\
		&=\frac{[\mathcal V'\cos\psi-\mathcal V(\gamma_s^{\rm eff})'\sin\psi]^2}
		{1-\mathcal V^2\cos^2\psi}.
		\label{eq:fisher_classical_interferometer}
	\end{align}
	When both $\mathcal V'=0$ and the quasistatic noise vanishes, the optimal quadrature point is $\psi=\pi/2$ modulo $\pi$. For general field-dependent visibility and effective phase, the optimal analyzer phase shifts because the parameter is encoded in both the fringe phase and its contrast. The symmetric-logarithmic derivative is
	\begin{equation}
		L_{B_z}=
		-\frac{\mathcal V\mathcal V'}{1-\mathcal V^2}I_2
		+\frac{\mathcal V'}{1-\mathcal V^2}\,\hat{\mathbf n}\cdot\boldsymbol\sigma
		+\mathcal V(\gamma_s^{\rm eff})'\,
		\hat{\mathbf n}_{\perp}\cdot\boldsymbol\sigma,
		\label{eq:interferometer_sld}
	\end{equation}
	where $\hat{\mathbf n}=(\cos\gamma_s^{\rm eff},\sin\gamma_s^{\rm eff},0)$ and
	$\hat{\mathbf n}_{\perp}=(-\sin\gamma_s^{\rm eff},\cos\gamma_s^{\rm eff},0)$. The optimal analyzer setting can be expressed as
	$\psi_{\rm opt}=-\operatorname{atan2}\!\left(\mathcal V(\gamma_s^{\rm eff})',\mathcal V'/(1-\mathcal V^2)\right)$ modulo $\pi$. A phase-adjustable two-port analyzer can therefore be aligned with the single-parameter SLD axis. Consequently, its optimized classical Fisher information reaches the QFI,
	\begin{equation}
		\max_{\varphi}F_{\rm cl}(B_z)=\mathcal F_{B_z}^{\rm int}.
		\label{eq:fisher_interferometer_attains_qfi}
	\end{equation}
	
	For comparison with the instantaneous eigenstate, whose QFI is $\mathcal F_{B_z}^{\rm inst}=\kappa_B^2\Delta_0^2/D_0^4$, the ratio is
	\begin{equation}
		\frac{\mathcal F_{B_z}^{\rm int}}{\mathcal F_{B_z}^{\rm inst}}
		=\frac{D_0^4}{\kappa_B^2\Delta_0^2}
		\left[\mathcal V^2\left(\partial_{B_z}\gamma_s^{\rm eff}\right)^2
		+\frac{(\partial_{B_z}\mathcal V)^2}{1-\mathcal V^2}\right].
		\label{eq:fisher_interferometer_ratio}
	\end{equation}
	This comparison uses different encoding resources: the interferometer probes the field over a complete geometric cycle, whereas the instantaneous benchmark uses one eigenstate at a fixed control point. In the noiseless-visibility limit, the ratio reduces to $\pi^2\mathcal V^2\sin^2\theta$.
	
\begin{figure*}[!t]
		\centering
		\includegraphics[width=0.96\textwidth]{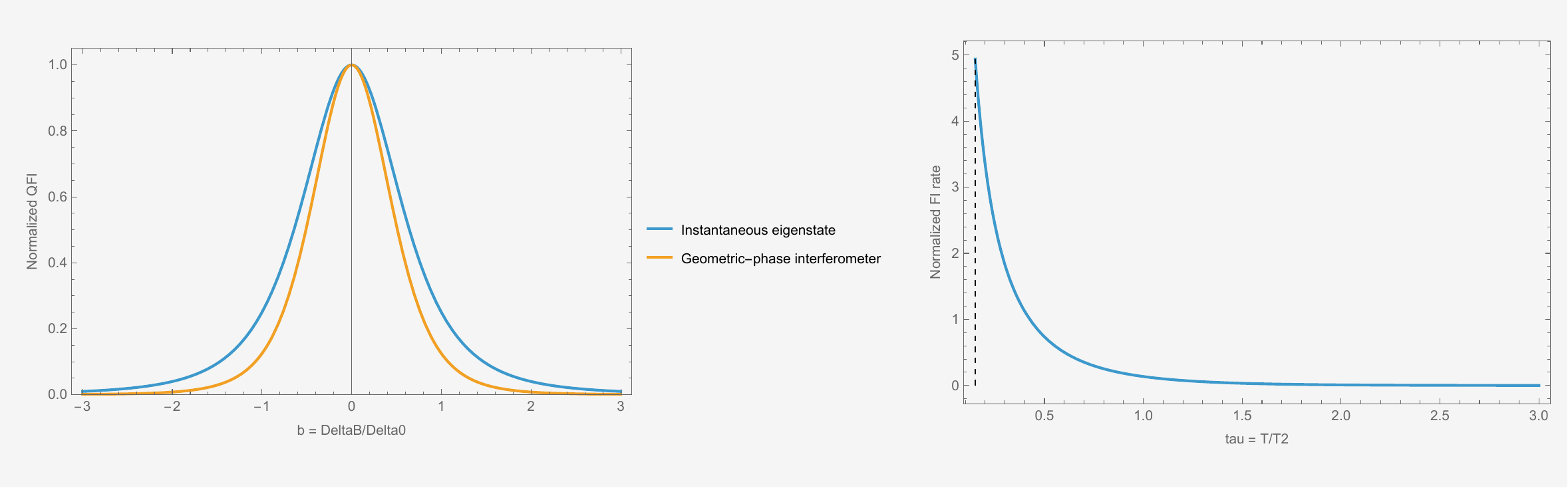}
		\caption{Quantum-metrology characteristics of the confined doublet. (a) Normalized magnetic-field QFI of an instantaneous eigenstate, $\mathcal F_{B_z}^{\rm inst}(B_z)/\mathcal F_{B_z}^{\rm inst}(0)=(1+b^2)^{-2}$, and of the geometric-phase interferometer in the noiseless-visibility limit, $\mathcal F_{B_z}^{\rm int}(B_z)/\mathcal F_{B_z}^{\rm int}(0)=(1+b^2)^{-3}$, where $b=\Delta_B/\Delta_0$ and the cycle duration is fixed. (b) Dimensionless Fisher-information rate $\dot{\mathcal F}_{B_z}^{\rm int}/\mathcal K=e^{-2\tau}/\tau$, with $\tau=T/T_2$ and $\mathcal K=\mathcal V_0^2\kappa_B^2\pi^2\Delta_0^4/(D_0^6T_2)$. The vertical dashed line marks the illustrative lower-cycle cutoff $\tau_{\rm ad}=0.15$; its device-specific value is determined by Eq.~\eqref{eq:tau_adiabatic_floor}. The rate panel is evaluated at a fixed magnetic working point. The quasistatic-noise correction to the phase and visibility is shown in Fig.~\ref{fig:material_decoherence}.}
		\label{fig:quantum_metrology}
	\end{figure*}

	A useful performance measure for repeated independent cycles is the Fisher-information rate. With $T=2\pi/\Omega$, the adiabaticity parameter $x=\hbar\Omega/(2\Delta_0)$ implies
	\begin{equation}
		T_{\rm ad}=\frac{\pi\hbar}{x_{\max}\Delta_0},\qquad
		\tau_{\rm ad}=\frac{T_{\rm ad}}{T_2}=\frac{\pi\hbar}{x_{\max}\Delta_0T_2},
		\label{eq:tau_adiabatic_floor}
	\end{equation}
	where $x_{\max}$ is fixed by the tolerated nonadiabatic-transition probability. The illustrative vertical marker in Fig.~\ref{fig:quantum_metrology} uses $\tau_{\rm ad}=0.15$; a device-specific value follows from its $\Delta_0$, $T_2$, and selected transition tolerance.
	\begin{equation}
		\dot{\mathcal F}_{B_z}^{\rm int}
		=\frac{1}{T}\left[
		\mathcal V^2\left(\partial_{B_z}\gamma_s^{\rm eff}\right)^2
		+\frac{(\partial_{B_z}\mathcal V)^2}{1-\mathcal V^2}
		\right].
		\label{eq:fisher_information_rate}
	\end{equation}
	The rate includes bath-induced loss of path coherence and quasistatic control noise. It assumes that preparation and readout overheads are negligible; such overheads can be included by replacing $T$ with the full repetition time. For fixed mean $\Delta_0$ and $B_z$, the operating frequency is selected as the largest value consistent with the chosen nonadiabatic-transition tolerance. Sensor design therefore balances geometric sensitivity, cycle duration, path coherence, control stability, and external-state isolation.
	
	Figure~\ref{fig:quantum_metrology} summarizes the ideal field dependence and the finite-coherence Fisher-information rate. The effect of exact quasistatic-noise averaging is displayed separately in Fig.~\ref{fig:material_decoherence}.
	
	\section{Discussion and conclusions}
	\label{sec:discussion}
	
	We have developed an effective description connecting quadrupolar boundary control, quantum geometry, driven dynamics, and optical response in a spherical hard-wall confinement model. The first-order shape perturbation couples the $m=+1$ and $m=-1$ states within a fixed $l=1$ multiplet and produces a two-level Hamiltonian with a conical degeneracy in the $(\lambda_1,\lambda_2)$ plane. Its quantum metric is nonzero and has rank one away from the degeneracy, while its local Berry curvature vanishes there. A loop enclosing the degeneracy yields a Berry phase of $\pi$ modulo $2\pi$.
	
	A fixed axial quadrupole bias separates the $m=0$ state from the selected doublet. The leading orbital Zeeman coupling supplies an independent $\sigma_z$ component, so the degeneracy becomes an isolated Weyl point in the synthetic control space $(\lambda_1,\lambda_2,\Delta_B)$. We derived the full two-level quantum metric and Berry curvature, obtained unit Chern numbers of opposite sign for the two branches, and found a continuously tunable Berry phase for loops at finite magnetic bias. The sign of the Chern number expressed in terms of the laboratory field depends on the charge and on the chosen coordinate orientation; the convention used in the text is stated explicitly.
	
	Independently driven damped modes generate the two acoustic coordinates and support the circular trajectory for detuned as well as resonant bare frequencies. In the magnetically biased case, the driven doublet is exactly solvable in a rotating frame. Its field-dependent quasienergies and optical sideband weights provide a spectroscopic probe of the Floquet-state composition, while phase-sensitive interferometry maps the geometric phase and, across a family of loops, the Berry curvature and its integrated Chern number.
	
	The external-state admixture calculation establishes a controlled example: on the chosen control ellipsoid, both excited-branch admixture norms and the ground-state norm remain below four percent, while the gap to the $m=0$ level stays above $0.9\Delta_{\rm sep}$. This verifies the perturbative isolation of the doublet for the parameters used in the topological analysis. The material mapping then identifies how the model coordinates are obtained from the normal interface displacement and how hydrostatic deformation-potential and piezoelectric terms enter the projected conduction-band Hamiltonian. A first device-scale screen using published InAs/GaAs SAW amplitudes shows that two independent in-plane strain directions can span the quadrupolar control plane, while Rayleigh-mode shear and axial strain provide additional leakage and gap-modulation channels. The measured gigahertz SAW amplitudes provide a benchmark for the required actuation: the present orbital-control criterion calls for enhanced local strain per displacement and compensation of intrinsic $p$-shell anisotropy. For a nondispersive propagating SAW, the ratio $\hbar\Omega/(2\Delta_0)$ is frequency independent at fixed local displacement, so frequency selection optimizes coherence and readout after the strain target is met. The cited SAW experiments benchmark mechanical actuation and interband optical modulation, whereas the optical lines derived here are intraband predictions of the single-conduction-electron model. The Floquet-Markov formulation expresses orbital relaxation and dephasing through sideband-resolved bath spectra and Floquet matrix elements. Quasistatic magnetic and acoustic-amplitude fluctuations produce distinct signatures in the interferometric visibility and in the QFI, providing measurable diagnostics of control stability.
	
	The quantum metric also determines the QFIM of the projected eigenstates. We derived local precision bounds for the quadrupolar orientation and the orbital magnetic field, identified the SLD incompatibility associated with the nonzero Berry curvature, and showed that the optimal two-port interferometric measurement attains the QFI of its dephased phase-encoded probe. The Fisher-information rate makes explicit the design trade-off between adiabatic transport and finite coherence time.
	
	The resulting theory provides an analytically controlled benchmark for engineering and probing a Weyl point in the parameter space of a confined quantum system. Its central predictions are the quantized Berry-curvature flux, the continuously tunable geometric phase, field-dependent Floquet sidebands, and precision bounds that remain explicitly connected to the visibility and bath spectrum. A device-level evaluation follows by supplying the heterostructure band parameters, elastic eigenmodes, interface transfer coefficients, piezoelectric solution, and phonon spectral densities. The present InAs/GaAs screening makes the required acoustic enhancement and static-anisotropy compensation explicit, providing quantitative criteria for selecting or engineering a suitable dot platform. These inputs enter the projected Hamiltonian and Floquet-Markov rates without changing the quantum-geometric structure, provided the doublet remains isolated and the control surface stays gapped.
	
	\begin{acknowledgments}
		The author thanks the Research Deputy of the University of Qom for its support.

	\end{acknowledgments}
	
	\section*{Data availability}
	No new experimental data were generated in this theoretical study. The numerical scripts used for device-scale screening, external-state-admixture estimates, Gaussian-noise averages, and figure generation are available from the corresponding author upon reasonable request.
	

\end{document}